\documentclass[amsmath,showpacs,nofootinbib,11pt,superscriptaddress]{revtex4-2}
\usepackage{graphicx}
\usepackage{dcolumn}
\usepackage{bm}
\usepackage{subcaption}
\usepackage{color} 
\usepackage{slashed}
\usepackage{float}
\usepackage{amsfonts}
\usepackage{multirow}
\DeclareUnicodeCharacter{202F}{\nobreak\thinspace}
\begin{document}
\newcommand{\overlr}{\stackrel{\leftrightarrow}{\partial}}
\newcommand{\hs}{\hspace*{0.5cm}}
\newcommand{\vs}{\vspace*{0.5cm}}
\newcommand{\be}{\begin{equation}}
\newcommand{\ee}{\end{equation}}
\newcommand{\bea}{\begin{eqnarray}}
\newcommand{\eea}{\end{eqnarray}}
\newcommand{\beal}{\begin{align}}
\newcommand{\eeal}{\end{align}}
\newcommand{\ben}{\begin{enumerate}}
\newcommand{\een}{\end{enumerate}}
\newcommand{\bde}{\begin{widetext}}
\newcommand{\ede}{\end{widetext}}
\newcommand{\nn}{\nonumber}
\newcommand{\crn}{\nonumber \\}
\newcommand{\Tr}{\mathrm{Tr}}
\newcommand{\non}{\nonumber}
\newcommand{\noi}{\noindent}
\newcommand{\al}{\alpha}
\newcommand{\la}{\lambda}
\newcommand{\bet}{\beta}
\newcommand{\ga}{\gamma}
\newcommand{\va}{\varphi}
\newcommand{\om}{\omega}
\newcommand{\pa}{\partial}
\newcommand{\+}{\dagger}
\newcommand{\fr}{\frac}
\newcommand{\bc}{\begin{center}}
\newcommand{\ec}{\end{center}}
\newcommand{\Ga}{\Gamma}
\newcommand{\de}{\delta}
\newcommand{\De}{\Delta}
\newcommand{\ep}{\epsilon}
\newcommand{\varep}{\varepsilon}
\newcommand{\ka}{\kappa}
\newcommand{\La}{\Lambda}
\newcommand{\si}{\sigma}
\newcommand{\Si}{\Sigma}
\newcommand{\ta}{\tau}
\newcommand{\up}{\upsilon}
\newcommand{\Up}{\Upsilon}
\newcommand{\ze}{\zeta}
\newcommand{\ps}{\psi}
\newcommand{\Ps}{\Psi}
\newcommand{\ph}{\phi}
\newcommand{\vph}{\varphi}
\newcommand{\Ph}{\Phi}
\newcommand{\Om}{\Omega}
\newcommand{\AdrHEPC}{Phenikaa Institute for Advanced Study, Phenikaa University, Nguyen Trac, Duong Noi, Hanoi 100000, Vietnam}
\newcommand{\AdrH}{Institute of Physics, Vietnam Academy of Science and Technology, 10 Dao Tan, Giang Vo, Hanoi 100000, Vietnam}

\title{Flavor hierarchies, dark matter, and gravitational waves\\ from a family-dependent $U(1)_R$ gauge symmetry}

\author{D. T. Binh}
\email{dinhthanhbinh@tdtu.edu.vn}
\affiliation{Laboratory of Advanced Materials and Natural Resources, Institute for
Advanced Study in Technology, Ton Duc Thang University, Ho Chi Minh City, Vietnam}
\affiliation{Faculty of Applied Sciences, Ton Duc Thang University, Ho Chi Minh City, Vietnam}
\author{N. T. Duy}
\email{ntduy@iop.vast.vn}
\affiliation{\AdrH}
\author{Cao H. Nam}
\email{caohoangnam@duytan.edu.vn}
\affiliation{Institute of Theoretical and Applied Research, Duy Tan University, Hanoi 100000, Vietnam}
\affiliation{School of Engineering and Technology, Duy Tan University, Da Nang 550000, Vietnam}
\author{Do Thi Ha}
\email{hak37sp2spl@gmail.com}
\affiliation{Tran Quoc Tuan University - First Army Academy, Doai Phuong, Hanoi 100000, Vietnam}
\author{Duong Van Loi}
\email{loi.duongvan@phenikaa-uni.edu.vn (corresponding author)}
\affiliation{\AdrHEPC} 

\date{\today}

\begin{abstract}
We propose a family-dependent $U(1)_R$ gauge extension of the Standard Model connecting fermion mass hierarchies, neutrino masses, dark matter, and gravitational waves. Radiatively induced Higgs vacuum expectation values account for the observed charged-fermion mass hierarchies without strongly hierarchical Yukawa couplings. Light neutrino masses arise through a scotoseesaw mechanism, while a residual gauge symmetry emerging from spontaneous $U(1)_R$ symmetry breaking stabilizes a Majorana dark matter candidate. Near the pseudo-Dirac limit, efficient gauge-mediated coannihilation reproduces the observed relic abundance while strongly suppressing direct detection signals. The breaking of $U(1)_R$ can proceed through a strong first-order cosmological phase transition that completes before dark matter freeze-out. The resulting gravitational-wave spectra reach peak amplitudes of order $10^{-8}$ at millihertz frequencies, offering a complementary probe of the underlying flavor-dependent gauge symmetry at future space-based observatories.
\end{abstract}

\maketitle

\section{Introduction}\label{sec:introduction}
Despite its remarkable success in describing fundamental particles and their interactions, the Standard Model (SM) leaves several fundamental questions unanswered. Among these are the pronounced hierarchies in charged fermion masses~\cite{ParticleDataGroup:2026aaa}, the small but nonzero masses of neutrinos~\cite{Kajita:2016cak,McDonald:2016ixn}, and the existence of dark matter (DM) in the Universe~\cite{Planck:2018vyg}. In particular, the observed charged fermion masses span several orders of magnitude, which in the SM are accommodated by introducing strongly hierarchical Yukawa couplings without an underlying dynamical explanation. The fact that the three fermion generations transform identically under the SM gauge symmetry suggests that the observed flavor structure may originate from a more fundamental gauge symmetry that distinguishes different fermion generations.

A particularly attractive approach to addressing the flavor puzzle is to extend the SM gauge symmetry by introducing generation-dependent Abelian gauge charges. Such charges may arise from a generalization of the conventional baryon and lepton numbers or from a decomposition of the SM hypercharge into generation-dependent Abelian charges~\cite{FernandezNavarro:2023rhv,FernandezNavarro:2024hnv,Davighi:2023evx,VanDong:2022cin,VanLoi:2023utt,VanLoi:2023kgl,VanLoi:2024ptt,VanLoi:2025fmy,Duy:2026jgj}. These extensions provide a natural framework for distinguishing fermion generations, generating nonzero neutrino masses, and accommodating viable DM candidates. In this context, right-handed gauge symmetries are particularly interesting because they distinguish right-handed fermions while preserving the universal gauge structure of the left-handed fermion doublets.

Several mechanisms have been proposed to explain the observed fermion mass hierarchies. In the well-known Froggatt--Nielsen mechanism \cite{Froggatt:1978nt,Leurer:1992wg,Leurer:1993gy}, hierarchical effective Yukawa couplings arise from higher-dimensional operators involving scalar fields responsible for the spontaneous breaking of a flavor symmetry. An alternative possibility is to attribute the observed mass hierarchies to hierarchical vacuum expectation values (VEVs) of different Higgs doublets, rather than to strongly hierarchical Yukawa couplings~\cite{Chang:1986bp,Kanemura:2012rj,Kanemura:2013qva}. Furthermore, it was shown that a family-dependent $U(1)_R$ gauge symmetry can naturally induce a small Higgs VEV at the one-loop level, thereby accounting for the lightness of the first two generations relative to the third generation~\cite{Nomura:2017ezy,VanLoi:2026vqn}. Nevertheless, a further distinction between the first and second generations is desirable to explain the mass hierarchy among all three generations~\cite{Duy:2026jgj}.

In this work, we propose a family-dependent $U(1)_R$ gauge extension of the SM that simultaneously addresses charged-fermion mass hierarchies, neutrino masses, and DM. The distinct $U(1)_R$ charges of the three generations of right-handed charged fermions require three Higgs doublets, two of which acquire radiatively induced VEVs following spontaneous $U(1)_R$ symmetry breaking. The resulting hierarchical vacuum structure accounts for the observed charged-fermion mass hierarchies without invoking strongly hierarchical Yukawa couplings. Meanwhile, the residual discrete symmetry emerging from $U(1)_R$ symmetry breaking not only distinguishes the inert scalars responsible for the radiative generation of the Higgs VEVs but also governs neutrino mass generation through the interplay between the tree-level type-I seesaw and the one-loop scotogenic mechanism~\cite{Minkowski:1977sc,GellMann:1980vs,Yanagida:1979as,Glashow:1979nm,Mohapatra:1979ia,Mohapatra:1980yp,Lazarides:1980nt,Schechter:1980gr,Schechter:1981cv,Ma:2006km}, realizing a scotoseesaw scenario~\cite{Kubo:2006rm,Rojas:2018wym}. The same symmetry stabilizes the lightest parity-odd particle, providing a natural DM candidate.

An intriguing consequence of this framework is that the spontaneous breaking of $U(1)_R$ may leave observable imprints in the early Universe. If this symmetry is broken through a first-order cosmological phase transition, bubble nucleation and expansion, together with the subsequent plasma dynamics, can generate a stochastic gravitational-wave (GW) background~\cite{Kamionkowski:1993fg,Caprini:2009yp,Hindmarsh:2015qta,Weir:2017wfa,Hindmarsh:2017gnf,Ellis:2018mja,Madge:2018gfl,Brdar:2018num,Alves:2018jsw,Angelescu:2018dkk,Addazi:2018nzm,Athron:2019teq,Hasegawa:2019amx,Alanne:2019bsm}. GW observations thus provide a complementary probe of symmetry-breaking dynamics beyond conventional particle physics experiments~\cite{Maggiore:1999vm,LIGOScientific:2016aoc,LIGOScientific:2021nrg,Caldwell:2022qsj,LISACosmologyWorkingGroup:2022jok,NANOGrav:2023gor,NANOGrav:2023hvm,Xu:2023wog,EPTA:2023fyk}.

In connection with the origin of fermion mass hierarchies, GW signatures have been explored in cosmological phase transitions associated with family-dependent gauge symmetries~\cite{Greljo:2019xan} and Froggatt--Nielsen models~\cite{Ringe:2022rjx}, as well as in cosmic string networks arising from the breaking of gauged flavor symmetries~\cite{Blasi:2024vew}. First-order phase transitions in extended dark sectors have also been investigated as sources of stochastic GWs~\cite{Breitbach:2018ddu}. Unlike Froggatt--Nielsen scenarios, the present framework attributes fermion mass hierarchies to radiatively induced Higgs VEVs and relates their origin to the gauge symmetry responsible for neutrino mass generation and DM stability. We therefore investigate whether the same symmetry-breaking scale can simultaneously accommodate the observed DM relic abundance and yield detectable GW signals.

The remainder of this paper is organized as follows. In Sec.~\ref{model}, we introduce the model, including its gauge structure, particle content, symmetry breaking, and scalar mass spectrum. In Sec.~\ref{fermionmass}, we discuss the generation of fermion masses and mixing. In Sec.~\ref{sec:DM}, we investigate DM phenomenology, focusing on the relic abundance and direct detection. In Sec.~\ref{sec:GW}, we analyze the cosmological phase transition and the resulting GW spectra. Finally, we conclude in Sec.~\ref{conclusion}.

\section{\label{model}The model}
\subsection{Gauge symmetry and particle content}
We consider a simple extension of the SM based on the gauge symmetry
\be G_\mathrm{SM}\otimes U(1)_R, \ee
where $G_{\rm SM}\equiv SU(3)_C\otimes SU(2)_L\otimes U(1)_Y$ denotes the SM gauge group. Unlike family-universal Abelian extensions, the additional $U(1)_R$ symmetry is family dependent and acts exclusively on right-handed fermions, with all left-handed fermions remaining neutral. The resulting charge assignments allow different fermion generations to couple to different Higgs doublets. As discussed below, only one Higgs doublet acquires a VEV at tree level, while the other two develop radiatively induced VEVs following spontaneous $U(1)_R$ symmetry breaking. This vacuum structure provides a mechanism for generating the charged-fermion mass hierarchy.

The fermion content and the corresponding charge assignments are summarized in Table~\ref{tab1}. The $U(1)_R$ charges are chosen to ensure the cancellation of all gauge and mixed gravitational anomalies. For each fermion species $f=u,d,e,\nu$, we denote the $U(1)_R$ charge of the right-handed fermion in generation $a$ by $r_{f_a}$. Requiring the cancellation of the $[SU(3)_C]^2U(1)_R$, $[\text{Gravity}]^2U(1)_R$, and $[U(1)_R]^3$ anomalies separately for each fermion species leads to $r_{f_1}+r_{f_2}+r_{f_3}=0$ and $r_{f_1}^3+r_{f_2}^3+r_{f_3}^3=0$. Using the identity $a^3+b^3+c^3-3abc=(a+b+c)(a^2+b^2+c^2-ab-bc-ca)$, these relations imply $r_{f_1}r_{f_2}r_{f_3}=0$. Thus, at least one generation is neutral under $U(1)_R$. We choose $r_{f_3}=0$, yielding $r_{f_1}=-r_{f_2}\equiv r_f$. The remaining mixed anomalies, $[U(1)_Y]^2U(1)_R$ and $U(1)_Y[U(1)_R]^2$, then require $2r_u^2=r_d^2+r_e^2$. We adopt the solution $r_d=r_e=-r_u$ and normalize the charges by setting $r_u=6r$, where $r$ is an arbitrary nonzero parameter. The right-handed neutrinos are assigned charges $(-r,r,0)$, which preserve anomaly cancellation and permit the Yukawa interactions needed for neutrino-mass generation. With these assignments, all gauge and mixed gravitational anomalies vanish, while the right-handed neutrinos are introduced to generate neutrino masses rather than to restore anomaly cancellation.

\begin{table}[t]
\bc
\begin{tabular}{lccccccccccccc}
\hline\hline
Field & $q_{aL}=(u_{aL}, d_{aL})^T$ & $u_{1R}$ & $u_{2R}$ & $u_{3R}$ & $d_{1R}$ & $d_{2R}$ & $d_{3R}$\\ \hline
$G_\mathrm{SM}$ & $({\bf 3},{\bf 2},\fr 1 6)$ & $({\bf 3},{\bf 1},\fr 2 3)$ & $({\bf 3},{\bf 1},\fr 2 3)$ & $({\bf 3},{\bf 1},\fr 2 3)$ & $({\bf 3},{\bf 1},-\fr 1 3)$ & $({\bf 3},{\bf 1},-\fr 1 3)$ & $({\bf 3},{\bf 1},-\fr 1 3)$\\
$U(1)_R$ & $0$ & $6r$ & $-6r$ & $0$ & $-6r$ & $6r$ & $0$\\
$P_R$ & $+$ & $+$ & $+$ & $+$ & $+$ & $+$ & $+$ \\\hline
Field & $l_{aL}=(\nu_{aL},e_{aL})^T$ & $e_{1R}$ & $e_{2R}$ & $e_{3R}$ & $\nu_{1R}$ & $\nu_{2R}$ & $\nu_{3R}$\\ \hline
$G_\mathrm{SM}$ & $({\bf 1},{\bf 2},-\fr 1 2)$ & $({\bf 1},{\bf 1},-1)$ & $({\bf 1},{\bf 1},-1)$ & $({\bf 1},{\bf 1},-1)$ & $({\bf 1},{\bf 1},0)$ & $({\bf 1},{\bf 1},0)$ & $({\bf 1},{\bf 1},0)$\\
$U(1)_R$ & $0$ & $-6r$ & $6r$ & $0$ & $-r$ & $r$ & $0$\\
$P_R$ & $+$ & $+$ & $+$ & $+$ & $-$ & $-$ & $+$\\
\hline\hline
\end{tabular}
\caption[]{\label{tab1}Fermion content and charge assignments under $G_{\rm SM}\otimes U(1)_R$. The residual parity is given by $P_R=(-1)^{R/r}$.}
\ec
\end{table}

The scalar sector comprises three Higgs doublets $\phi_{1,2,3}$, a complex singlet $\chi$, an inert doublet $\eta$, and three inert singlets $\rho_{1,2,3}$, whose quantum numbers are listed in Table~\ref{tab2}. The singlet $\chi$ is responsible for spontaneous $U(1)_R$ symmetry breaking, while $\phi_3$ serves as the SM-like Higgs doublet. The additional scalars facilitate the radiative generation of the VEVs of $\phi_{1,2}$ and the scotogenic mechanism for neutrino masses. When $\chi$ acquires a nonzero VEV, $U(1)_R$ is spontaneously broken to a residual discrete symmetry, $P_R=(-1)^{R/r}$. As shown in Table~\ref{tab2}, the scalar fields acquiring VEVs are even under $P_R$, whereas the inert fields $\eta$ and $\rho_{1,2,3}$ are odd. Consequently, the residual parity remains unbroken in the desired vacuum configuration, stabilizing the lightest $P_R$-odd particle and constraining the interactions responsible for radiative mass generation.

\begin{table}[t]
\bc
\begin{tabular}{lccccccccccccc}
\hline\hline
Field & $\phi_1=\begin{pmatrix} \phi^+_1\\ \phi^0_1 \end{pmatrix}$ & $\phi_2=\begin{pmatrix} \phi^+_2\\ \phi^0_2 \end{pmatrix}$ & $\phi_3=\begin{pmatrix} \phi^+_3\\ \phi^0_3 \end{pmatrix}$ & $\chi$ & $\eta=\begin{pmatrix} \eta^+\\ \eta^0 \end{pmatrix}$ & $\rho_1$ & $\rho_2$ & $\rho_3$\\ \hline
$G_\mathrm{SM}$ & $({\bf 1},{\bf 2},\fr 1 2)$ & $({\bf 1},{\bf 2},\fr 1 2)$ & $({\bf 1},{\bf 2},\fr 1 2)$ & $({\bf 1},{\bf 1},0)$ & $({\bf 1},{\bf 2},\fr 1 2)$ & $({\bf 1},{\bf 1},0)$ & $({\bf 1},{\bf 1},0)$ & $({\bf 1},{\bf 1},0)$\\
$U(1)_R$ & $6r$ & $-6r$ & $0$ & $2r$ & $-r$ & $r$ & $3r$ & $5r$\\
$P_R$ & $+$ & $+$ & $+$ & $+$ & $-$ & $-$ & $-$ & $-$\\
VEV & $\fr{v_1}{\sqrt2}$ & $\fr{v_2}{\sqrt2}$ & $\fr{v_3}{\sqrt2}$ & $\frac{\La}{\sqrt2}$& $0$ & $0$ & $0$ & $0$\\
\hline\hline
\end{tabular}
\caption[]{\label{tab2}Scalar content and charge assignments under $G_{\rm SM}\otimes U(1)_R$. The last row shows the VEVs, where only $\phi_{1,2,3}$ and $\chi$ acquire VEVs, while the $P_R$-odd scalars remain inert.}
\ec
\end{table}

\subsection{Scalar potential and symmetry breaking}\label{sec:scalarpotential}
\subsubsection{Scalar potential}
For the scalar content given in Table~II, the most general renormalizable scalar potential invariant under $G_{\mathrm{SM}}\otimes U(1)_R$ can be decomposed as $V=V_{\mathrm{even}}+V_{\mathrm{odd}}+V_{\mathrm{mix}}$, where $V_{\mathrm{even}}$ and $V_{\mathrm{odd}}$ involve exclusively $P_R$-even and $P_R$-odd scalar fields, respectively, while $V_{\mathrm{mix}}$ describes the interactions between the two sectors. Explicitly, we have
\bea
V_{\rm even} &=& \mu_1^2\, \phi_1^\dagger \phi_1 + \mu_2^2\, \phi_2^\dagger \phi_2 +\mu_3^2\, \phi_3^\dagger \phi_3 + \mu_4^2\, \chi^* \chi + \la_1 (\phi_1^\dagger \phi_1)^2 + \la_2 (\phi_2^\dagger \phi_2)^2 + \la_3 (\phi_3^\dagger \phi_3)^2\crn
&& + \la_4 (\chi^* \chi)^2 + (\phi_3^\dagger \phi_3)(\la_5 \phi_1^\dagger \phi_1+ \la_6 \phi_2^\dagger \phi_2+ \la_7 \chi^* \chi)+ \la_8 (\phi_3^\dagger \phi_1)(\phi_1^\dagger \phi_3)\crn
&&+ \la_9 (\phi_3^\dagger \phi_2)(\phi_2^\dagger \phi_3)+ (\phi_2^\dagger \phi_2)(\la_{10}\phi_1^\dagger \phi_1+ \la_{11}\chi^* \chi)+ \la_{12} (\phi_2^\dagger \phi_1)(\phi_1^\dagger \phi_2)+ \la_{13}(\phi_1^\dagger \phi_1)(\chi^* \chi)\crn
&&+[\la_{14}(\phi_3^\dagger \phi_1)(\phi_3^\dagger \phi_2)+ \text{H.c.}],\eea
\bea
V_{\rm odd} &=& \mu_5^2\, \eta^\dagger\eta + \mu_6^2\, \rho_1^*\rho_1 + \mu_7^2\, \rho_2^*\rho_2 + \mu_8^2\, \rho_3^*\rho_3 + \la_{15} (\eta^\dagger\eta)^2 + \la_{16} (\rho_1^*\rho_1)^2+ \la_{17} (\rho_2^*\rho_2)^2 \crn
&& + \la_{18} (\rho_3^*\rho_3)^2+ (\eta^\dagger\eta)(\la_{19}\rho_1^*\rho_1+ \la_{20}\rho_2^*\rho_2+ \la_{21}\rho_3^*\rho_3)+ (\rho_1^*\rho_1)(\la_{22}\rho_2^*\rho_2+ \la_{23} \rho_3^* \rho_3)\crn
&&+ \la_{24} (\rho_2^*\rho_2)(\rho_3^*\rho_3)+[\la_{25}\rho_1^3\rho_2^*+\la_{26}\rho_1^2\rho_2\rho_3^*+\la_{27}\rho_1^*\rho_2^2\rho_3^*+ \text{H.c.}],\eea
and
\bea
V_{\rm mix} &=&(\phi_3^\dagger \phi_3)(\la_{28}\eta^\dagger \eta+\la_{29} \rho_1^*\rho_1+\la_{30} \rho_2^*\rho_2+\la_{31} \rho_3^*\rho_3)+\la_{32} (\phi_3^\dagger\eta)(\eta^\dagger\phi_3)\crn
&&+ (\phi_2^\dagger \phi_2)(\la_{33}\eta^\dagger\eta+\la_{34}\rho_1^*\rho_1+\la_{35}\rho_2^*\rho_2+\la_{36}\rho_3^*\rho_3)+\la_{37}(\phi_2^\dagger\eta)(\eta^\dagger\phi_2)\crn
&&+(\phi_1^\dagger \phi_1)(\la_{38}\eta^\dagger\eta+\la_{39}\rho_1^*\rho_1+\la_{40}\rho_2^*\rho_2+\la_{41}\rho_3^*\rho_3)+\la_{42} (\phi_1^\dagger\eta)(\eta^\dagger\phi_1)\crn
&&+(\chi^*\chi)(\la_{43}\eta^\dagger\eta+\la_{44}\rho_1^*\rho_1+\la_{45}\rho_2^*\rho_2+\la_{46}\rho_3^*\rho_3)\crn
&&+[\tilde{\mu}_1(\phi_3^\dagger \eta)\rho_1+\tilde{\mu}_2\chi^*\rho_1^2+\tilde{\mu}_3(\phi_2^\dagger \eta)\rho_3^*+\tilde{\mu}_4\chi\rho_1\rho_2^*+\tilde{\mu}_5\chi\rho_2\rho_3^*+ \la_{47}(\phi_3^\dagger \eta)\chi\rho_1^*\crn
&& + \la_{48}(\phi_3^\dagger \eta)\chi^*\rho_2+\la_{49}(\phi_1^\dagger\eta)\chi\rho_3+\la_{50}(\phi_2^\dagger\eta)\chi^*\rho_2^*+\la_{51}\chi^2\rho_1^*\rho_2^*+\la_{52}\chi^2\rho_1\rho_3^*\crn
&&+\la_{53}(\phi_1^\dagger\phi_3)\rho_1\rho_3
+\la_{54}(\phi_1^\dagger\phi_3)\rho_2^2+\la_{55}(\phi_3^\dagger\phi_2)\rho_1\rho_3
+\la_{56}(\phi_3^\dagger\phi_2)\rho_2^2+\text{H.c.}].
\eea
Here, $\la_i$ are dimensionless quartic couplings, whereas $\mu_i^2$ and $\tilde{\mu}_i$ have mass dimensions two and one, respectively. In general, the coefficients of the non-Hermitian operators, namely $\la_{14}$, $\la_{25,26,27}$, $\la_{47,\ldots,56}$, and $\tilde{\mu}_{1,\ldots,5}$, can be complex. Throughout this work, we assume all scalar potential parameters to be real, thus restricting our analysis to a CP-conserving scalar potential.

The scalar potential plays a central role in the present framework. In addition to governing the spontaneous breaking of $U(1)_R$ and the electroweak symmetry, the interactions between the $P_R$-even and $P_R$-odd scalars are responsible for the radiative generation of hierarchical Higgs VEVs and enter the determination of the thermal effective potential relevant to the cosmological phase transition.

\subsubsection{Boundedness-from-below conditions}\label{sec:BFB}
To ensure that the scalar potential is bounded from below (BFB), we require its quartic part, denoted by $V_4$, to be strictly positive along all nonzero field directions. Introducing the nonnegative variables $X=(|\phi_1|^2,|\phi_2|^2,|\phi_3|^2,|\chi|^2,
|\eta|^2,|\rho_1|^2,|\rho_2|^2,|\rho_3|^2)$, and employing the Cauchy--Schwarz and weighted arithmetic--geometric mean inequalities to bound the orientation- and phase-dependent quartic interactions, we obtain
\be
V_4\geq V_{\mathrm{lower}}=\sum_{i=1}^{8}a_iX_i^2+\sum_{i<j}b_{ij}X_iX_j,
\label{eq:Vlower}
\ee
where the diagonal coefficients are
\begin{align}
a_1&=\la_1,\hs a_2=\la_2,\hs a_3=\la_3,\hs a_4=\la_4,\hs a_5=\la_{15},\\
a_6&=\la_{16}-|\la_{25}|,\hs
a_7=\la_{17}-|\la_{27}|-|\la_{54}|-|\la_{56}|,\hs
a_8=\la_{18},
\end{align}
and the independent mixed coefficients are
\begin{align}
b_{12}&=\la_{10}+\min(0,\la_{12}),\hs
b_{13}=\la_5+\min(0,\la_8)-|\la_{14}|-|\la_{53}|-|\la_{54}|,\\
b_{14}&=\la_{13},\hs b_{15}=\la_{38}+\min(0,\la_{42})-\frac12|\la_{49}|,\hs 
b_{16}=\la_{39},\hs b_{17}=\la_{40},\\
b_{18}&=\la_{41},\hs b_{23}=\la_6+\min(0,\la_9)-|\la_{14}|-|\la_{55}|-|\la_{56}|,\hs b_{24}=\la_{11},\\
b_{25}&=\la_{33}+\min(0,\la_{37})-\frac45|\la_{50}|,\hs
b_{26}=\la_{34},\hs b_{27}=\la_{35},\hs b_{28}=\la_{36},\\
b_{34}&=\la_7,\hs b_{35}=\la_{28}+\min(0,\la_{32})-\frac3{10}|\la_{47}|-\frac35|\la_{48}|,\hs b_{36}=\la_{29},\\
b_{37}&=\la_{30},\hs b_{38}=\la_{31},\hs b_{45}=\la_{43},\hs b_{46}=\la_{44}-\frac{10}{3}|\la_{47}|-|\la_{51}|-|\la_{52}|,\\
b_{47}&=\la_{45}-\frac53|\la_{48}|-\frac54|\la_{50}|-|\la_{51}|,\hs
b_{48}=\la_{46}-2|\la_{49}|-|\la_{52}|,\\
b_{56}&=\la_{19},\hs b_{57}=\la_{20},\hs b_{58}=\la_{21},\hs
b_{67}=\la_{22}-|\la_{25}|-|\la_{26}|,\\
b_{68}&=\la_{23}-|\la_{26}|-|\la_{27}|-|\la_{53}|-|\la_{55}|,\hs
b_{78}=\la_{24}.
\end{align}
Defining $b_{ji}=b_{ij}$, we introduce the symmetric matrix $\mathcal{B}$ as
\be
\mathcal{B}_{ii}=a_i,\hs
\mathcal{B}_{ij}=\frac12\min(0,b_{ij}),\hs i\neq j,
\ee
we obtain $V_4\geq V_{\mathrm{lower}}\geq
X^T\mathcal{B}X$. A sufficient BFB condition is therefore $\mathrm{Eig}_{\min}(\mathcal{B})>0$. Although sufficient rather than necessary, this condition provides a convenient criterion for restricting the scalar parameter space in our numerical analysis.

\subsubsection{Vacuum structure and radiatively induced VEVs}\label{sec:vacuum}
At tree level, we consider a vacuum configuration in which only $\phi_3$ and $\chi$ acquire nonzero VEVs,
\be
\langle\phi_3\rangle=\frac{1}{\sqrt{2}}
\begin{pmatrix}0\\v_3\end{pmatrix},\hs \langle\chi\rangle=\frac{\La}{\sqrt{2}},
\ee
while $\langle\phi_{1,2}\rangle=\langle\eta\rangle=\langle\rho_{1,2,3}\rangle=0$. We assume $\mu_{1,2,5,6,7,8}^2>0$ and $\mu_{3,4}^2<0$, consistent with the desired vacuum configuration. The stationarity conditions in the $(\phi_3,\chi)$ sector are
\be
\mu_3^2=-\la_3v_3^2-\frac12\la_7\La^2,\hs \mu_4^2=-\la_4\La^2-\frac12\la_7v_3^2,
\ee
which yield
\be
v_3^2=\frac{2\la_7\mu_4^2-4\la_4\mu_3^2}{4\la_3\la_4-\la_7^2},\hs \La^2=\frac{2\la_7\mu_3^2-4\la_3\mu_4^2}{4\la_3\la_4-\la_7^2}.
\ee
For $4\la_3\la_4>\la_7^2$, the desired hierarchy $\La\gg v_3>0$ requires $0<2\la_7\mu_4^2-4\la_4\mu_3^2\ll 2\la_7\mu_3^2-4\la_3\mu_4^2$. The corresponding tree-level vacuum energy is $V_{\mathrm{vac}}=-\frac14 \left(\la_3v_3^4+\la_4\La^4+\la_7v_3^2\La^2\right)$. Using the stationarity conditions, the potential restricted to the $(\phi_3,\chi)$ subspace can be expressed as $V_{3\chi}-V_{\mathrm{vac}}
=\la_3(\delta X_3)^2+\la_4(\delta X_4)^2 +\la_7\delta X_3\delta X_4$, where $\delta X_3=\phi_3^\dagger\phi_3-v_3^2/2$ and $\delta X_4=|\chi|^2-\La^2/2$. Hence, the conditions
\be
\la_3>0,\hs 4\la_3\la_4>\la_7^2
\label{eq:vacuumstability}
\ee
ensure that the desired configuration is the global minimum within the $(\phi_3,\chi)$ subspace.

\begin{figure}[t]
\centering
\includegraphics[scale=0.7]{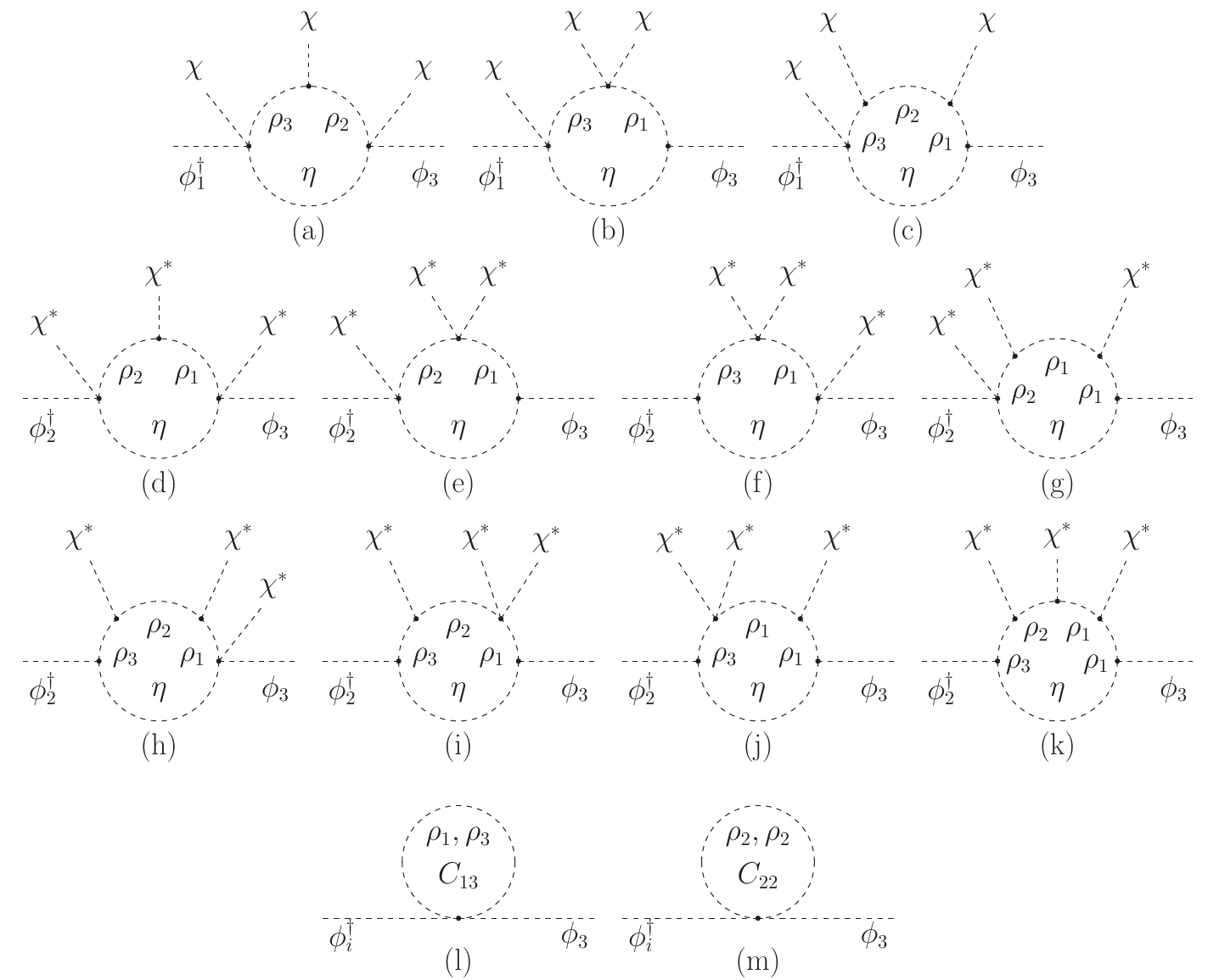}
\caption{One-loop Feynman diagrams generating the effective bilinear parameters $\mu_{31}^2$ (a--c) and $\mu_{32}^2$ (d--k), together with the additional quartic contributions (l,m). Diagrams (l) and (m) involve the full mixed inert-singlet propagators connecting $\rho_1$ and $\rho_3$, and two $\rho_2$ fields, respectively, for $i=1$, with the corresponding complex-conjugate fields for $i=2$.}
\label{bilinearloops}
\end{figure}

The $U(1)_R$ gauge symmetry forbids the bilinear operators $\phi_3^\dagger\phi_1$ and $\phi_3^\dagger\phi_2$ before symmetry breaking. After spontaneous $U(1)_R$ symmetry breaking, however, these operators are generated radiatively through loops involving the $P_R$-odd scalars, as illustrated in Fig.~\ref{bilinearloops}. The resulting effective scalar potential contains\footnote{The bilinear term $\mu_{21}^2\phi_2^\dagger\phi_1+\mathrm{H.c.}$ can also be generated radiatively through the dimension-eight operator $(\phi_2^\dagger\phi_1)(\chi^*)^6$. We have numerically verified that its contribution has a negligible impact on the VEV hierarchy and the CP-even scalar mass spectrum for the representative benchmark.}
\be
V_{\mathrm{eff}}\supset\mu_{31}^2(\phi_3^\dagger\phi_1+\mathrm{H.c.})+\mu_{32}^2(\phi_3^\dagger\phi_2+\mathrm{H.c.}).
\label{eq:effectivebilinear}
\ee
At leading order in the effective operator expansion, the triangle contributions in the mass-insertion approximation are given by
\begin{align}
(\mu_{31}^2)_{\mathrm{tri}}&=\frac{\la_{49}\La^3}{32\sqrt{2}\pi^2}
\left[\la_{48}\tilde{\mu}_5 F(x_3,x_2,z)+\la_{52}\tilde{\mu}_1 F(x_3,x_1,z)\right],\\
(\mu_{32}^2)_{\mathrm{tri}}&=\frac{\La^3}{32\sqrt{2}\pi^2}
\left[\la_{50}(\la_{47}\tilde{\mu}_4+\la_{51}\tilde{\mu}_1)F(x_2,x_1,z)+\la_{47}\la_{52}\tilde{\mu}_3F(x_3,x_1,z)\right],
\label{eq:bilineartriangle}
\end{align}
where $x_a=m_{\rho_a}^2$, $z=m_\eta^2$, and the finite loop function is defined by
\be
F(x,y,z)=\frac{xy\ln(x/y)+yz\ln(y/z)+zx\ln(z/x)}{(x-y)(y-z)(x-z)}.
\ee
The corresponding box contributions are
\begin{align}
(\mu_{31}^2)_{\mathrm{box}}&=-\frac{\La^3}{32\sqrt{2}\pi^2}\la_{49}\tilde{\mu}_1\tilde{\mu}_4\tilde{\mu}_5G(x_1,x_2,x_3,z),\\
(\mu_{32}^2)_{\mathrm{box}}&=-\frac{\La^3}{32\sqrt{2}\pi^2}
\left[2\la_{50}\tilde{\mu}_1\tilde{\mu}_2\tilde{\mu}_4G(x_1,x_1,x_2,z)+(\la_{47}\tilde{\mu}_4+\la_{51}\tilde{\mu}_1)\tilde{\mu}_3\tilde{\mu}_5G(x_1,x_2,x_3,z)\right.\nonumber\\
&\left.\quad+2\la_{52}\tilde{\mu}_1\tilde{\mu}_2\tilde{\mu}_3G(x_1,x_1,x_3,z)\right].
\label{eq:bilinearbox}
\end{align}
A further pentagon contribution arises for $\mu_{32}^2$,
\be
(\mu_{32}^2)_{\mathrm{pent}}=\frac{\La^3}{16\sqrt{2}\pi^2}\tilde{\mu}_1\tilde{\mu}_2\tilde{\mu}_3\tilde{\mu}_4\tilde{\mu}_5J(x_1,x_1,x_2,x_3,z).
\label{eq:bilinearpentagon}
\ee
The loop functions $G$ and $J$ are defined by
\bea
G(x,y,z,w)&=&\int_0^\infty\frac{t\,dt}{(t+x)(t+y)(t+z)(t+w)},\\
J(x,y,z,w,u)&=&\int_0^\infty\frac{t\,dt}{(t+x)(t+y)(t+z)(t+w)(t+u)}.
\eea
Although the box and pentagon diagrams involve additional mass insertions, they contribute to the same dimension-five operators as the triangle diagrams and are not suppressed by additional loop factors.

The quartic interactions proportional to $\la_{53,\ldots,56}$ provide further contributions,
\be
(\mu_{31}^2)_{\mathrm{quartic}}=\la_{53}C_{13}+\la_{54}C_{22},\hs
(\mu_{32}^2)_{\mathrm{quartic}}=\la_{55}C_{13}+\la_{56}C_{22},
\ee
where $C_{ab}=\frac{1}{32\pi^2}[(\mathcal{K}_R)_{ab}-(\mathcal{K}_I)_{ab}]$ and $\mathcal{K}_{R,I}=\mathcal{M}_{\rho,R,I}^2[\ln(\mathcal{M}_{\rho,R,I}^2/Q^2)-\mathbf{1}]$. Here, $\mathcal{M}_{\rho,R,I}^2$ denote the CP-even and CP-odd inert-singlet mass-squared matrices evaluated at $\chi=\La/\sqrt{2}$ with vanishing doublet backgrounds. Combining the above contributions, the induced bilinear parameters are approximately given by
\begin{align}
\mu_{31}^2&\simeq(\mu_{31}^2)_{\mathrm{tri}}+(\mu_{31}^2)_{\mathrm{box}}+\la_{53}C_{13}+\la_{54}C_{22},\\
\mu_{32}^2&\simeq(\mu_{32}^2)_{\mathrm{tri}}+(\mu_{32}^2)_{\mathrm{box}}+(\mu_{32}^2)_{\mathrm{pent}}+\la_{55}C_{13}+\la_{56}C_{22}.
\label{eq:bilinearapprox}
\end{align}

The interaction-basis mass parameters entering the loop functions are approximately given by
\begin{align}
m_\eta^2&\simeq\mu_5^2+\frac12\la_{43}\La^2+\frac12(\la_{28}+\la_{32})v_3^2,
\label{meta}\\
m_{\rho_a}^2&\simeq\mu_{a+5}^2+\frac12\la_{a+43}\La^2+\frac12\la_{a+28}v_3^2,\hs a=1,2,3.
\label{mrho}
\end{align}
These parameters correspond to the diagonal mass terms rather than the physical scalar masses obtained by diagonalizing the complete inert scalar mass matrices. For matching the bilinear operators before electroweak symmetry breaking, the doublet VEVs are set to zero. Beyond the mass-insertion approximation, we generalize the Coleman--Weinberg potential in Eq.~(\ref{eq:CWpotential}) to the neutral scalar backgrounds $s=(s_1,s_2,s_3,s_\chi)$. The complete one-loop bilinear parameters are then obtained as
\be
\mu_{3i}^2=\left.\frac{\partial^2 V_{\mathrm{CW}}^{\mathrm{odd}}(s)}{\partial s_3\partial s_i}\right|_{s_1=s_2=s_3=0,\,s_\chi=\La},\hs i=1,2,
\label{eq:completebilinear}
\ee
where $V_{\mathrm{CW}}^{\mathrm{odd}}(s)$ denotes the contribution of the $P_R$-odd scalars to the Coleman--Weinberg potential. This expression incorporates the full inert-scalar mixing and resums all mass insertions at the one-loop level. We adopt this expression in our numerical analysis.

Following electroweak symmetry breaking, the radiatively generated bilinear terms induce tadpoles for $\phi_1$ and $\phi_2$, leading to nonzero VEVs $v_1$ and $v_2$. In the limit $v_{1,2}\ll v_3$, the corresponding stationarity conditions reduce to
\be
\begin{pmatrix}D_1&K\\K&D_2\end{pmatrix}
\begin{pmatrix}v_1\\v_2\end{pmatrix}
\simeq-2v_3\begin{pmatrix}
\mu_{31}^2\\\mu_{32}^2\end{pmatrix},
\ee
where $D_1=2\mu_1^2+(\la_5+\la_8)v_3^2+\la_{13}\La^2$, $D_2=2\mu_2^2+(\la_6+\la_9)v_3^2+\la_{11}\La^2$, and $K=\la_{14}v_3^2$. Defining $\Delta=D_1D_2-K^2$, we obtain
\be
v_1\simeq-\frac{2v_3}{\Delta}(D_2\mu_{31}^2-K\mu_{32}^2),\hs v_2\simeq-\frac{2v_3}{\Delta}
(D_1\mu_{32}^2-K\mu_{31}^2).
\ee
According to Sylvester's criterion, local stability along the induced-VEV directions requires $D_1>0$ and $\Delta>0$. Under these conditions, the desired hierarchy of real and positive VEVs, $0<v_1\ll v_2\ll v_3$, is realized for $0<K\mu_{32}^2-D_2\mu_{31}^2
\ll K\mu_{31}^2-D_1\mu_{32}^2$ and $2(K\mu_{31}^2-D_1\mu_{32}^2)\ll\Delta$.

When the contributions involving $K$ are subleading, the induced VEVs simplify to $v_1\simeq-2v_3\mu_{31}^2/D_1$ and $v_2\simeq-2v_3\mu_{32}^2/D_2$, yielding $v_1/v_2\simeq (D_2/D_1)(\mu_{31}^2/\mu_{32}^2)$. For comparable $D_1$ and $D_2$, the hierarchy $|\mu_{31}^2|\ll|\mu_{32}^2|$ is directly transmitted to the induced VEVs. Such a hierarchy can originate from the relative magnitudes of the scalar couplings, the inert scalar masses entering the loop functions, or a combination of both. More generally, when the $K$-dependent correction to the denominator remains small, the VEV ratio becomes
\be
\frac{v_1}{v_2}\simeq-\frac{\la_{14}v_3^2}{D_1}+\frac{D_2\mu_{31}^2}{D_1\mu_{32}^2}.
\ee
Thus, the quartic coupling $\la_{14}$ provides an additional contribution to the VEV hierarchy, even when $\mu_{31}^2$ is strongly suppressed.

The resulting vacuum structure satisfies
\be
0<v_1\ll v_2\ll v_3\ll\La,\hs v^2=v_1^2+v_2^2+v_3^2\simeq(246~\mathrm{GeV})^2.
\label{eq:VEVhierarchy}
\ee
This hierarchical vacuum structure is transmitted to the charged-fermion mass matrices through the family-dependent Yukawa interactions, providing a dynamical explanation for the observed mass hierarchies without requiring strongly hierarchical Yukawa couplings.

The conditions derived above establish the global minimum within the $(\phi_3,\chi)$ subspace of the tree-level potential and local stability along the radiatively induced VEV directions within the linearized approximation. Stability along the remaining physical scalar directions is examined through the scalar mass spectrum in the following subsection. These conditions alone do not establish global stability in the full scalar field space.

\subsection{Scalar mass spectrum}\label{sec:scalarspectrum}
\subsubsection{$P_R$-even scalar spectrum}
The $P_R$-even scalar fields are parametrized as
\be
\phi_a=\begin{pmatrix}\phi_a^+\\(v_a+S_a+iA_a)/\sqrt{2}\end{pmatrix},
\hs \chi=\frac{\La+S_\chi+iA_\chi}{\sqrt{2}},
\ee
where $a=1,2,3$. The spontaneous symmetry breaking follows the pattern
\be
SU(2)_L\otimes U(1)_Y\otimes U(1)_R\longrightarrow U(1)_Q\otimes P_R.
\ee
Of the fourteen real degrees of freedom in the $P_R$-even scalar sector, four are absorbed by the massive gauge bosons $W^\pm$, $Z$, and $Z'$. The remaining ten degrees of freedom correspond to two charged Higgs pairs, two CP-odd neutral scalars, and four CP-even neutral scalars.

In the charged scalar basis $\Phi^\pm=(\phi_1^\pm,\phi_2^\pm,\phi_3^\pm)^T$, the independent off-diagonal entries of the mass-squared matrix $M_C^2$ are given by $(M_C^2)_{12}=\frac12\la_{12}v_1v_2$, $(M_C^2)_{13}=\mu_{31}^2+\frac12(\la_{14}v_2+\la_8v_1)v_3$, and $(M_C^2)_{23}=\mu_{32}^2+\frac12(\la_{14}v_1+\la_9v_2)v_3$. Upon imposing the stationarity conditions, the diagonal entries can be expressed as $(M_C^2)_{aa}=-\frac{1}{v_a}\sum_{b\neq a}(M_C^2)_{ab}v_b$ for $a=1,2,3$. The charged Goldstone boson is exactly identified as
\be
G_W^\pm=\frac{v_1\phi_1^\pm+v_2\phi_2^\pm+v_3\phi_3^\pm}{v}.
\ee
The charged scalar mass eigenstates are defined by
\be
\Phi^\pm=O_C(G_W^\pm,H_1^\pm,H_2^\pm)^T,
\ee
where the orthogonal matrix $O_C$ satisfies $O_C^TM_C^2O_C=\mathrm{diag}(0,m_{H_1^\pm}^2,m_{H_2^\pm}^2)$. In the hierarchical VEV limit $v_1\ll v_2\ll v_3$, one has $G_W^\pm\simeq\phi_3^\pm$, while the two physical charged Higgs bosons are predominantly composed of $\phi_1^\pm$ and $\phi_2^\pm$.

In the neutral CP-odd sector, the two Goldstone directions associated with the broken neutral gauge generators span the space generated by the vectors $\boldsymbol{g}_Z=(v_1,v_2,v_3,0)^T$ and $\boldsymbol{g}_R=(6v_1,-6v_2,0,2\La)^T$. The would-be Goldstone bosons absorbed by $Z$ and $Z'$ are orthonormal linear combinations of these directions. In the hierarchical VEV limit, they approximately reduce to $G_Z\simeq A_3$ and $G_{Z'}\simeq A_\chi$. The two directions orthogonal to the Goldstone subspace define the physical CP-odd scalar sector, predominantly composed of $A_1$ and $A_2$. Neglecting corrections suppressed by the small ratios $v_{1,2}/v_3$ and $v_{1,2}/\La$, the physical CP-odd mass-squared matrix can be approximated by
\be
M_A^2\simeq
\begin{pmatrix}
-\dfrac{v_3\mu_{31}^2}{v_1}-\dfrac{\la_{14}v_2v_3^2}{2v_1}
&-\dfrac12\la_{14}v_3^2\\
-\dfrac12\la_{14}v_3^2&
-\dfrac{v_3\mu_{32}^2}{v_2}-\dfrac{\la_{14}v_1v_3^2}{2v_2}
\end{pmatrix}.
\ee
The two physical CP-odd scalars, denoted by $\mathcal{A}_{1,2}$, are obtained by diagonalizing this matrix, with $m_{\mathcal{A}_1}\leq m_{\mathcal{A}_2}$.

We next consider the CP-even neutral sector in the basis $S=(S_1,S_2,S_3,S_\chi)^T$. Treating the radiatively generated bilinear parameters as fixed coefficients in the broken-phase effective potential, the independent entries of the mass-squared matrix $M_S^2$ are\footnote{For the representative benchmark, we have numerically verified that retaining the $\chi$ dependence of the radiatively induced bilinear parameters has a negligible impact on the scalar mass spectrum and modifies the estimated SI DM--nucleon cross sections by about $10\%$, without affecting our phenomenological conclusions.}
\begin{align}
(M_S^2)_{11}&=2\la_1v_1^2-\frac{\la_{14}v_2v_3^2}{2v_1}-\frac{\mu_{31}^2v_3}{v_1},\hs 
(M_S^2)_{22}=2\la_2v_2^2-\frac{\la_{14}v_1v_3^2}{2v_2}-\frac{\mu_{32}^2v_3}{v_2},\\
(M_S^2)_{33}&=2\la_3v_3^2-\frac{\mu_{31}^2v_1+\mu_{32}^2v_2}{v_3},\hs (M_S^2)_{12}=(\la_{10}+\la_{12})v_1v_2+\frac{\la_{14}v_3^2}{2},\\
(M_S^2)_{13}&=\mu_{31}^2+(\la_5+\la_8)v_1v_3+\la_{14}v_2v_3,\hs (M_S^2)_{23}=\mu_{32}^2+(\la_6+\la_9)v_2v_3+\la_{14}v_1v_3,\\
(M_S^2)_{14}&=\la_{13}v_1\La,\hs (M_S^2)_{24}=\la_{11}v_2\La,\hs (M_S^2)_{34}=\la_7v_3\La, \hs (M_S^2)_{44}=2\la_4\La^2.
\end{align}
The four physical CP-even scalars are defined by
\be
h_i=O_{1i}S_1+O_{2i}S_2+O_{3i}S_3+O_{\chi i}S_\chi,\hs i=1,\ldots,4,
\ee
where the orthogonal matrix $O$ satisfies $O^TM_S^2O=\mathrm{diag}(m_{h_1}^2,m_{h_2}^2,m_{h_3}^2,m_{h_4}^2)$, with the mass eigenstates ordered as $m_{h_1}\leq m_{h_2}\leq m_{h_3}\leq m_{h_4}$. To ensure local stability of the vacuum along the $P_R$-even directions, all physical scalar squared masses in this sector are required to be positive.

The SM Higgs direction is identified as
\be
H_{\mathrm{SM}}=\frac{v_1S_1+v_2S_2+v_3S_3}{v}\simeq S_3.
\ee
The hierarchical VEV structure favors approximate alignment within the doublet sector, provided that the off-diagonal mass terms are sufficiently suppressed relative to the corresponding mass splittings. Meanwhile, mixing between $H_{\mathrm{SM}}$ and $S_\chi$ is predominantly governed by the portal coupling $\la_7$ and the corresponding mass splitting in the hierarchical VEV limit. Neglecting scalar mixing and the VEV-suppressed contributions from radiatively induced bilinear terms, the predominantly $\phi_3$- and $\chi$-like states have masses
\be
m_{h_1}^2\simeq2\la_3v_3^2,\hs m_{h_4}^2\simeq2\la_4\La^2,
\ee
for the mass ordering considered in our numerical analysis. The lightest CP-even scalar $h\equiv h_1$ is identified with the observed Higgs boson of mass $m_h\simeq125~\mathrm{GeV}$ and is required to be approximately aligned with $H_{\mathrm{SM}}$.

Neglecting the tiny $Z$--$Z'$ mixing, the couplings of $h_i$ to the weak gauge bosons, normalized to the corresponding SM Higgs couplings, are given by
\be
\kappa_{iV}=\frac{v_1O_{1i}+v_2O_{2i}+v_3O_{3i}}{v},
\hs V=W,Z.
\ee
The SM-like Higgs alignment corresponds to $|\kappa_{1V}|\simeq1$.

\subsubsection{$P_R$-odd scalar spectrum}
The $P_R$-odd scalar sector consists of the inert doublet $\eta$ and three complex singlets $\rho_{1,2,3}$, none of which acquire a nonzero VEV. The charged component of $\eta$ forms a physical charged scalar $\eta^\pm$, with mass squared
\be
m_{\eta^\pm}^2=\mu_5^2+\frac12\left(\la_{38}v_1^2+\la_{33}v_2^2+\la_{28}v_3^2+\la_{43}\La^2\right).\ee
The neutral components are parametrized as
\be
\eta^0=\frac{R+iI}{\sqrt{2}},\hs\rho_a=\frac{R_a+iI_a}{\sqrt{2}},\hs a=1,2,3.
\ee
In the CP-even and CP-odd bases, $S_R=(R,R_1,R_2,R_3)^T$ and $S_I=(I,I_1,I_2,I_3)^T$, the corresponding mass-squared matrices, denoted by $M_R^2$ and $M_I^2$, are obtained by evaluating the second derivatives of the scalar potential at the vacuum configuration. For convenience, we introduce $M_+^2\equiv M_R^2$ and $M_-^2\equiv M_I^2$. Their independent diagonal entries are
\begin{align}
(M_\pm^2)_{11}&=m_\eta^2+\frac12\left[(\la_{33}+\la_{37})v_2^2+(\la_{38}+\la_{42})v_1^2\right],\\
(M_\pm^2)_{22}&=m_{\rho_1}^2+\frac12(\la_{34}v_2^2+\la_{39}v_1^2)\pm\sqrt{2}\tilde{\mu}_2\La,\\
(M_\pm^2)_{33}&=m_{\rho_2}^2+\frac12(\la_{35}v_2^2+\la_{40}v_1^2)\pm(\la_{54}v_1+\la_{56}v_2)v_3,\\ 
(M_\pm^2)_{44}&=m_{\rho_3}^2+\frac12(\la_{36}v_2^2+\la_{41}v_1^2),
\end{align}
while the off-diagonal entries are
\begin{align}
(M_\pm^2)_{12}&=\frac12
(\la_{47}\La\pm\sqrt{2}\tilde{\mu}_1)v_3,\hs (M_\pm^2)_{13}=\frac12
(\la_{50}v_2\pm\la_{48}v_3)\La,\\
(M_\pm^2)_{14}&=\frac12(\sqrt{2}\tilde{\mu}_3v_2\pm\la_{49}\La v_1),\hs (M_\pm^2)_{23}=\frac12(\sqrt{2}\tilde{\mu}_4\pm\la_{51}\La)\La,\\
(M_\pm^2)_{24}&=\frac12\la_{52}\La^2\pm\frac12(\la_{53}v_1+\la_{55}v_2)v_3,\hs (M_\pm^2)_{34}=\frac{1}{\sqrt{2}}\tilde{\mu}_5\La.
\end{align}
Here, $m_\eta^2$ and $m_{\rho_a}^2$ are the interaction-basis mass parameters introduced in Eqs.~(\ref{meta}) and (\ref{mrho}). The upper and lower signs correspond to the CP-even and CP-odd sectors, respectively.

The neutral scalar mass eigenstates are defined through the orthogonal transformations $S_R=O_R(\mathcal{R}_1,\mathcal{R}_2,\mathcal{R}_3,\mathcal{R}_4)^T$ and $S_I=O_I(\mathcal{I}_1,\mathcal{I}_2,\mathcal{I}_3,\mathcal{I}_4)^T$, where $O_R^TM_R^2O_R=\mathrm{diag}(m_{\mathcal{R}_1}^2,m_{\mathcal{R}_2}^2,
m_{\mathcal{R}_3}^2,m_{\mathcal{R}_4}^2)$ and $O_I^TM_I^2O_I=\mathrm{diag}
(m_{\mathcal{I}_1}^2,m_{\mathcal{I}_2}^2,m_{\mathcal{I}_3}^2,m_{\mathcal{I}_4}^2)$.
The mass eigenstates are ordered by increasing mass, and their inert-doublet fractions are given by $|(O_R)_{1j}|^2$ and $|(O_I)_{1j}|^2$, respectively.

The different contributions of the trilinear and quartic interactions to $M_R^2$ and $M_I^2$ generate mass splittings and differences in scalar mixing between the two CP sectors. These differences play an essential role in the radiative generation of neutrino masses, as discussed in the following section.

To ensure local stability of the vacuum along the $P_R$-odd scalar directions, we require $m_{\eta^\pm}^2>0$, $m_{\mathcal{R}_j}^2>0$, and $m_{\mathcal{I}_j}^2>0$, where $j=1,\ldots,4$. Furthermore, for the lightest $P_R$-odd Majorana fermion $N_1$ to constitute the lightest parity-odd particle, its mass must satisfy $M_{N_1}<\min\{m_{\eta^\pm},m_{\mathcal{R}_j},m_{\mathcal{I}_j}\}$. Its stability is then ensured by the residual symmetry $P_R$.

The complete scalar sector thus contains 24 real degrees of freedom, four of which are absorbed by the massive gauge bosons, leaving 20 physical scalar degrees of freedom. The field-dependent masses of the scalar modes, including the would-be Goldstone modes, together with those of the relevant gauge bosons and fermions, enter the zero-temperature and finite-temperature effective potentials governing the cosmological phase transition.

\section{\label{fermionmass}Mass and mixing of fermions}
\subsection{Charged fermions}
The charged-fermion Yukawa interactions are given by
\be \mathcal{L} \supset h^d_{ai}\bar{q}_{aL}\phi_i d_{iR}+ h^u_{ai}\bar{q}_{aL}\tilde{\phi}_i u_{iR}+ h^e_{ai}\bar{l}_{aL}\phi_i e_{iR} +\mathrm{H.c.},
\ee
where $a,i=1,2,3$. The family-dependent $U(1)_R$ charges dictate that each right-handed fermion of the $i$-th family couples to the corresponding scalar doublet $\phi_i$. After symmetry breaking, the charged-fermion mass matrices take the common form
\be
M_f=-\frac{1}{\sqrt2}(v_1h_1^f,v_2h_2^f,v_3h_3^f),\hs f=u,d,e,
\ee
where $h_i^f=(h_{1i}^f,h_{2i}^f,h_{3i}^f)^T$. They are diagonalized by bi-unitary transformations, $V_L^{f\dag}M_fV_R^f=\hat{M}_f=\mathrm{diag}(m_{f_1},m_{f_2},m_{f_3})$.

The origin of the charged-fermion mass hierarchy can be understood by examining $M_fM_f^\dag=\frac12\sum_{i=1}^3v_i^2h_i^fh_i^{f\dag}$. In the hierarchical VEV limit $v_1\ll v_2\ll v_3$, successive orthogonal projections of the Yukawa vectors yield
\be
m_{f_3}\simeq\frac{v_3}{\sqrt2}\|h_3^f\|,\hs
m_{f_2}\simeq\frac{v_2}{\sqrt2}\|h_{2\perp}^f\|,\hs
m_{f_1}\simeq\frac{v_1}{\sqrt2}\|h_{1\perp}^f\|,
\ee
where
\be
h_{2\perp}^f=(I-n_3^fn_3^{f\dag})h_2^f,\hs
h_{1\perp}^f=(I-n_3^fn_3^{f\dag}-n_2^fn_2^{f\dag})h_1^f,
\ee
with $n_3^f=h_3^f/\|h_3^f\|$ and $n_{1,2}^f=h_{1,2\perp}^f/\|h_{1,2\perp}^f\|$. Provided that the projected Yukawa norms are not strongly hierarchical, one obtains $m_{f_1}:m_{f_2}:m_{f_3}\sim v_1:v_2:v_3$. The observed fermion mass hierarchies can thus originate predominantly from the hierarchical VEVs rather than strongly hierarchical fundamental Yukawa couplings.

At leading order, $V_L^f\simeq(n_1^f,n_2^f,n_3^f)$, such that the CKM matrix is given by $(V_{\mathrm{CKM}})_{ij}=(V_L^{u\dag}V_L^d)_{ij}\simeq n_i^{u\dag}n_j^d$. Hence, quark mixing originates from the relative misalignment of the Yukawa directions in the up- and down-quark sectors. Finally, the exact relation $m_{f_1}m_{f_2}m_{f_3}=|\det M_f|=\frac{v_1v_2v_3}{2\sqrt2}|\det(h_1^f,h_2^f,h_3^f)|$
ensures that all charged fermions acquire nonzero masses when the three Yukawa vectors in each sector are linearly independent and all three VEVs are nonzero.

To illustrate the viability of the charged-fermion mass generation mechanism, we adopt the following fermion masses and quark mixing observables~\cite{Xing:2020ijf,ParticleDataGroup:2026aaa}:
\begin{eqnarray}
m_e&=&0.4883266(17)~\text{MeV},\hs m_\mu=102.87267(21)~\text{MeV},\hs m_\tau=1747.43(12)~\text{MeV},
\label{eq:Qsector-observables1}\\
m_u&=&1.24(22)~\text{MeV},\hs m_d=2.69(19)~\text{MeV},\hs m_s=53.5(4.6)~\text{MeV},\\
m_c&=&0.62(2)~\text{GeV},\hs m_b=2.86(3)~\text{GeV},\hs m_t=172.9(4)~\text{GeV},\\
\sin\theta_{12}&=&0.22517(68),\hs \sin\theta_{23}=0.04189^{+0.00081}_{-0.00069},\hs
\sin\theta_{13}=0.003763^{+0.000088}_{-0.000083},
\end{eqnarray}
and $J=(3.16^{+0.13}_{-0.11})\times10^{-5}$, where $\theta_{ij}$ are the CKM mixing angles and $J$ is the Jarlskog invariant.

Fixing the hierarchical VEVs as
\be
v_1=0.01~\mathrm{GeV},\hs v_2=1~\mathrm{GeV},\hs v_3\simeq246~\mathrm{GeV},
\ee
we obtain a representative set of Yukawa matrices reproducing the central values of the above observables:
\be
h^u \simeq 10^{-1}\begin{pmatrix}
-0.9477 & 0.9111+4.8590i & -6.0925-1.1894i\\
-0.7218+0.8639i & -3.2389+2.8699i & 5.7925+0.6847i\\
0.4265+0.8532i & -5.4904-1.8892i & -5.1230
\end{pmatrix},\ee
\be
h^d\simeq 10^{-2}\begin{pmatrix}
-21.1192-4.7027i & 0.0349+4.1223i & -1.0011-0.1553i\\
-11.9062+15.4052i & -3.6029+3.2251i & 0.9336+0.1393i\\
14.2179+19.9464i & -4.0371-0.7549i & -0.8864-0.0150i
\end{pmatrix},\ee
and
\be
h^e\simeq10^{-2}\begin{pmatrix}
-3.6005 & -7.7682-4.1118i & -0.1477+0.5871i\\
2.4695-3.4276i & -6.8911-4.5752i & 0.5365-0.1321i\\
3.9763+1.0349i & -7.5063+3.1049i & -0.5808
\end{pmatrix}.
\ee

To quantify the hierarchy among the Yukawa couplings, we define $\mathcal{H}_f\equiv \max_{i,j}|h^f_{ij}|/\min_{i,j}|h^f_{ij}|$ with $f=u,d,e$. For the above Yukawa matrices, we obtain $(\mathcal{H}_u,\mathcal{H}_d,\mathcal{H}_e)\simeq(6.55,27.63,15.91)$, which are substantially smaller than the corresponding fermion mass hierarchies. All Yukawa couplings remain perturbative. These results demonstrate that the hierarchical VEV structure can reproduce the observed charged-fermion mass hierarchies with relatively mild hierarchies among the fundamental Yukawa couplings, while accommodating the observed quark mixing.

\subsection{Neutral fermions}
\begin{figure}[t]
\centering
\includegraphics[scale=1]{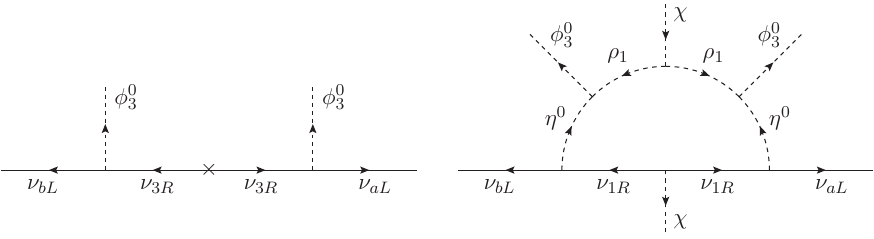}
\caption[]{Tree-level seesaw and representative one-loop scotogenic contributions to light-neutrino masses.}
\label{Plotneu}
\end{figure}

The light-neutrino masses arise from a combination of the tree-level type-I seesaw and one-loop scotogenic mechanisms. The relevant interactions are\footnote{The gauge symmetry also allows the Yukawa interactions $y_{13}\overline{\nu}_{1R}^c\nu_{3R}\rho_1+y_{23}\overline{\nu}^c_{2R}\nu_{3R}\rho_1^*+\mathrm{H.c.}$, which do not contribute to the tree-level neutral-fermion mass matrix since $\langle\rho_1\rangle=0$. Their effects are assumed to be negligible in the present analysis, while their potential role in leptogenesis and DM production is left for future investigation.}
\bea
\mathcal{L}&\supset&h_{a3}\bar{l}_{aL}\tilde{\phi}_3\nu_{3R}
+h_{a1}\bar{l}_{aL}\tilde{\eta}\nu_{1R}
-\frac12M_3\bar{\nu}_{3R}^c\nu_{3R}\crn
&&-M_{12}\bar{\nu}_{1R}^c\nu_{2R}
+\frac12f_1\bar{\nu}_{1R}^c\nu_{1R}\chi
+\frac12f_2\bar{\nu}_{2R}^c\nu_{2R}\chi^*
+\mathrm{H.c.},
\label{neutrinoYukawa}
\eea
where $a=1,2,3$. The residual parity $P_R$ distinguishes the two mechanisms: the $P_R$-even neutrino $\nu_{3R}$ generates the tree-level seesaw contribution, whereas the $P_R$-odd neutrinos $\nu_{1R}$ and $\nu_{2R}$ participate in the scotogenic mechanism, as illustrated in Fig.~\ref{Plotneu}.

After symmetry breaking, the Dirac mass vector is $m_D=-v_3h_3/\sqrt{2}$, where $h_i=(h_{1i},h_{2i},h_{3i})^T$. In the seesaw limit, the tree-level light-neutrino mass matrix is
\be
M_\nu^{\rm tree}=-m_DM_3^{-1}m_D^T
=-\frac{v_3^2}{2M_3}h_3h_3^T.
\label{MnuTree}
\ee
Meanwhile, the $P_R$-odd Majorana neutrinos acquire the mass matrix
\be
M_N=\begin{pmatrix}
-f_1\La/\sqrt{2}&M_{12}\\
M_{12}&-f_2\La/\sqrt{2}
\end{pmatrix},
\label{MNodd}
\ee
which is diagonalized by $U_N^TM_NU_N=\mathrm{diag}(M_{N_1},M_{N_2})$, with $0<M_{N_1}\leq M_{N_2}$. The interaction and mass eigenstates are related by
$\nu_{iR}=\sum_{k=1}^2(U_N)_{ik}N_{kR}$ for $i=1,2$. The scotogenic Yukawa interactions consequently become $\mathcal{L}\supset h_{a1}(U_N)_{1k}
\bar{l}_{aL}\tilde{\eta}N_{kR}+\mathrm{H.c.}$

Including all neutral $P_R$-odd scalars, the one-loop neutrino mass matrix takes the form $M_\nu^{\rm loop}=\mathcal{F}_Nh_1h_1^T$, where
\be
\mathcal{F}_N=\frac{1}{32\pi^2}
\sum_{k=1}^2(U_N)_{1k}^2M_{N_k}
\sum_{j=1}^4\left[
(O_R)_{1j}^2F_\nu(m_{\mathcal{R}_j}^2,M_{N_k}^2)
-(O_I)_{1j}^2F_\nu(m_{\mathcal{I}_j}^2,M_{N_k}^2)
\right],
\label{FNloop}
\ee
with $F_\nu(x,y)=x\ln(x/y)/(x-y)$. The radiative contribution vanishes when the CP-even and CP-odd scalar spectra and their corresponding inert-doublet projections coincide. In the exact pseudo-Dirac limit, the two Majorana contributions cancel, providing an additional suppression mechanism for radiative neutrino masses near this limit.

Combining both contributions, we obtain
\be
M_\nu=-\frac{v_3^2}{2M_3}h_3h_3^T
+\mathcal{F}_Nh_1h_1^T.
\label{MnuTotal}
\ee
For linearly independent Yukawa vectors $h_1$ and $h_3$ and nonvanishing coefficients, the resulting neutrino mass matrix has rank two, leaving one light neutrino massless at this order. Both normal and inverted mass orderings can therefore be accommodated in principle. In the convention
$\mathcal{L}_{\rm mass}\supset-\frac12\bar{\nu}_LM_\nu\nu_L^c+\mathrm{H.c.}$,
the neutrino mass matrix satisfies
$U_\nu^\dagger M_\nu U_\nu^*=\mathrm{diag}(m_1,m_2,m_3)$, and the leptonic mixing matrix is $U_{\rm PMNS}=V_{eL}^\dagger U_\nu$.

For the numerical analysis, we consider normal neutrino mass ordering and adopt the following benchmark values of the neutrino oscillation parameters consistent with the global analysis of oscillation data~\cite{Esteban:2024eli}: $\Delta m_{21}^2=7.49\times10^{-5}~\mathrm{eV}^2$, $\Delta m_{31}^2=2.51\times10^{-3}~\mathrm{eV}^2$, $\sin^2\theta_{12}=0.307$, $\sin^2\theta_{23}=0.561$, $\sin^2\theta_{13}=0.02195$, and $\delta_{\rm CP}=177^\circ$. We set the Majorana phases to zero and adopt the benchmark $\La\simeq33.297$ TeV, $M_3=\La$, $f_1=f_2\simeq-1.039\times10^{-4}$, and $M_{12}\simeq4.895$ TeV. The corresponding Majorana masses are $M_{N_1}\simeq4.89222~\mathrm{TeV}$ and $M_{N_2}\simeq4.89711~\mathrm{TeV}$, yielding a nearly degenerate Majorana pair. Using the physical inert scalar spectrum and mixing matrices, we obtain $\mathcal{F}_N\simeq4.890\times10^{-10}~\mathrm{GeV}$. The smallness of $\mathcal{F}_N$ originates from cancellations between the CP-even and CP-odd scalar contributions and between the two nearly degenerate Majorana neutrinos.

For this benchmark, the Yukawa vectors can be reconstructed as
\be
h_{a1}=\sqrt{\frac{m_2}{\mathcal{F}_N}}(U_\nu)_{a2},\hs
h_{a3}=i\sqrt{\frac{2M_3m_3}{v_3^2}}(U_\nu)_{a3},
\ee
where $U_\nu=V_{eL}U_{\rm PMNS}$. The resulting Yukawa norms are $\|h_1\|\simeq0.133$ and $\|h_3\|\simeq7.43\times10^{-6}$, reproducing the selected neutrino mass spectrum
\be
(m_1,m_2,m_3)=(0,8.65448,50.0999)~\mathrm{meV}.
\ee
This benchmark accommodates the observed neutrino oscillation parameters through perturbative Yukawa interactions, while providing a nearly degenerate Majorana pair relevant to DM coannihilation, as discussed below.

\section{Dark matter}\label{sec:DM}

\subsection{Dark matter candidate and relevant interactions}

The residual parity $P_R$ ensures the stability of the Majorana fermion $N_1$ provided that it is the lightest $P_R$-odd particle. Its phenomenology is governed by gauge, scalar, and scotogenic Yukawa interactions. Denoting the $U(1)_R$ gauge field by $B_R$ and neglecting both gauge kinetic mixing and $Z$--$Z'$ mass mixing, one has $Z'\simeq B_R$ and $m_{Z'}\simeq2g_R|r|\La$. In the Majorana mass basis, the gauge interactions are
\be
\mathcal{L}\supset-\frac{g_Rr}{2}Z'_\mu\sum_{i,j=1}^{2}
\overline{N}_i\gamma^\mu
\left[(C_N)_{ij}P_{\mathrm R}-(C_N)_{ij}^*P_{\mathrm L}\right]N_j,
\label{eq:DMgauge}
\ee
where $C_N=U_N^\dagger\mathrm{diag}(-1,1)U_N$ and $P_{\mathrm{L,R}}=(1\mp\gamma_5)/2$. For real Majorana mass parameters, $U_N$ can be decomposed into a real rotation with angle $\theta_N$ and a diagonal phase matrix $P_N$ ensuring positive Majorana masses. Accordingly,
\be
C_N=P_N^\dagger
\begin{pmatrix}
-\cos2\theta_N&\sin2\theta_N\\
\sin2\theta_N&\cos2\theta_N
\end{pmatrix}P_N.
\ee
Near the pseudo-Dirac limit, the diagonal axial-vector couplings are suppressed, whereas the off-diagonal vector coupling is enhanced, favoring DM coannihilation.

The corresponding $Z'$ interactions with SM charged fermions are
\be
\mathcal{L}\supset-g_RrZ'_\mu\sum_{f=u,d,e}
\overline{f}\gamma^\mu C_fP_{\mathrm R}f,
\label{eq:ZprimeSM}
\ee
where $C_u=6V_{uR}^\dagger\mathrm{diag}(1,-1,0)V_{uR}$ and $C_{d,e}=-6V_{d,eR}^\dagger\mathrm{diag}(1,-1,0)V_{d,eR}$. The interactions of the CP-even scalars with the Majorana and SM charged fermions are given by
\be
\mathcal{L}\supset-\frac12\sum_{k=1}^{4}\sum_{i,j=1}^{2}O_{\chi k}h_k\overline{N}_i
\left[(Y_N)_{ij}P_{\mathrm R}+(Y_N)_{ij}^*P_{\mathrm L}\right]N_j-\sum_{k=1}^{4}\sum_{f=u,d,e}h_k\left(\overline{f}_LY_k^ff_R+\mathrm{H.c.}\right),
\ee
with
\be
Y_N=-\frac{1}{\sqrt{2}}U_N^T\mathrm{diag}(f_1,f_2)U_N,\hs
Y_k^f=\widehat{M}_fV_{fR}^\dagger
\mathrm{diag}\left(\frac{O_{1k}}{v_1},
\frac{O_{2k}}{v_2},\frac{O_{3k}}{v_3}\right)V_{fR}.
\label{eq:DMscalarSM}
\ee
Furthermore, the scotogenic Yukawa interactions connect the Majorana fermions to SM leptons through the inert scalars,
\be
\mathcal{L}\supset\sum_{a=1}^{3}\sum_{i=1}^{2}
h_{a1}(U_N)_{1i}
\left(\overline{\nu}_{aL}\eta^{0*}
-\overline{e}_{aL}\eta^-\right)N_{iR}+\mathrm{H.c.},
\label{eq:DMlepton}
\ee
where $\eta^{0*}=\frac{1}{\sqrt{2}}\sum_{j=1}^{4}
[(O_R)_{1j}\mathcal{R}_j-i(O_I)_{1j}\mathcal{I}_j]$.

\subsection{Relic abundance}\label{sec:relicdensity}

We assume that the DM candidate $N_1$ was initially in thermal equilibrium with the primordial plasma and that its relic abundance was established through thermal freeze-out. The interactions introduced above allow the annihilation of $N_1$ into SM fermions through the $s$-channel exchange of $Z'$ and $h_k$, including both flavor-conserving and flavor-changing final states. The scotogenic Yukawa interactions also induce annihilation into leptons through the $t$- and $u$-channel exchange of inert scalars. Depending on the mass spectrum, additional channels into pairs of gauge bosons, scalars, and gauge--scalar final states may become kinematically accessible.

If other $P_R$-odd particles are sufficiently close in mass to $N_1$, their coannihilation processes must also be considered. Assuming rapid conversion processes maintain chemical equilibrium among these species, the evolution of their total number density $n=\sum_i n_i$ is governed by~\cite{Griest:1990kh,Edsjo:1997bg}
\be
\frac{dn}{dt}+3Hn=-\langle\sigma_{\mathrm{eff}}v_{\mathrm{rel}}\rangle
(n^2-n_{\mathrm{eq}}^2),
\label{eq:BoltzmannDM}
\ee
where $n_{\mathrm{eq}}=\sum_i n_i^{\mathrm{eq}}$. The effective thermally averaged cross section is
\be
\langle\sigma_{\mathrm{eff}}v_{\mathrm{rel}}\rangle
=\sum_{i,j}\langle\sigma_{ij}v_{ij}\rangle
\frac{n_i^{\mathrm{eq}}n_j^{\mathrm{eq}}}
{\left(\sum_k n_k^{\mathrm{eq}}\right)^2},
\label{eq:effectiveannihilation}
\ee
where $\sigma_{ij}$ denotes the total annihilation cross section of species $i$ and $j$ into $P_R$-even final states. In the nonrelativistic limit, the equilibrium fractions are $n_i^{\mathrm{eq}}/n_{\mathrm{eq}}=g_i(1+\Delta_i)^{3/2}e^{-x\Delta_i}/g_{\mathrm{eff}}(x)$, where $\Delta_i=(m_i-M_{N_1})/M_{N_1}$, $x=M_{N_1}/T$, and $g_{\mathrm{eff}}(x)=\sum_i g_i(1+\Delta_i)^{3/2}e^{-x\Delta_i}$. Thus, coannihilation contributions are exponentially suppressed for sufficiently large mass splittings.

The relativistic thermal average for species $i$ and $j$ is given by~\cite{Gondolo:1990dk,Edsjo:1997bg}
\be
\langle\sigma_{ij}v_{ij}\rangle(T)=
\frac{1}{8m_i^2m_j^2TK_2(m_i/T)K_2(m_j/T)}
\int_{(m_i+m_j)^2}^{\infty}ds\,
\frac{\sigma_{ij}(s)\lambda(s,m_i^2,m_j^2)}{\sqrt{s}}
K_1(\sqrt{s}/T),
\label{eq:thermalaverage}
\ee
where $K_{1,2}$ are the modified Bessel functions of the second kind and $\lambda(a,b,c)=a^2+b^2+c^2-2ab-2ac-2bc$. The thermal averaging is particularly important near mediator resonances and kinematic thresholds. In particular, the $Z'$-mediated annihilation and coannihilation rates can be resonantly enhanced near $m_i+m_j\simeq m_{Z'}$.

Defining the comoving abundance $Y=n/s_{\mathrm{ent}}$ and assuming conservation of comoving entropy, Eq.~(\ref{eq:BoltzmannDM}) becomes
\be
\frac{dY}{dx}=-\frac{s_{\mathrm{ent}}}{Hx}
\left(1+\frac{T}{3g_{*s}}\frac{dg_{*s}}{dT}\right)
\langle\sigma_{\mathrm{eff}}v_{\mathrm{rel}}\rangle
(Y^2-Y_{\mathrm{eq}}^2),
\label{eq:BoltzmannYield}
\ee
where $Y_{\mathrm{eq}}=n_{\mathrm{eq}}/s_{\mathrm{ent}}$ and, during radiation domination, $H(T)=\sqrt{4\pi^3g_*(T)/45}\,T^2/M_{\mathrm{Pl}}$ and $s_{\mathrm{ent}}(T)=2\pi^2g_{*s}(T)T^3/45$. Here, $g_*$ and $g_{*s}$ are the effective relativistic degrees of freedom contributing to the energy and entropy densities, respectively.

After freeze-out and the subsequent decay of the heavier $P_R$-odd particles into the stable DM candidate, the present-day relic abundance is
\be
\Omega_{N_1}h^2=\frac{M_{N_1}s_0Y_\infty}{\rho_c/h^2}
\simeq2.742\times10^8
\left(\frac{M_{N_1}}{\mathrm{GeV}}\right)Y_\infty,
\label{eq:DMrelic}
\ee
where $s_0$ is the present entropy density, $\rho_c$ is the critical density, and $Y_\infty$ is the asymptotic comoving abundance obtained by numerically solving Eq.~(\ref{eq:BoltzmannYield}). Requiring $N_1$ to account for the observed DM abundance, we impose $\Omega_{N_1}h^2=0.1200\pm0.0012$~\cite{Planck:2018vyg}.

Since the DM and mediator masses originate partly from spontaneous $U(1)_R$ symmetry breaking, the above freeze-out treatment assumes that the phase transition has completed and radiation domination has been recovered before DM freeze-out. The consistency of this assumption will be examined in the following section.

\subsection{Direct detection}\label{sec:directdetection}

At tree level, the leading nonrelativistic contributions to elastic DM--nucleon scattering arise from CP-even scalar and $Z'$ exchange. Owing to the Majorana nature of $N_1$, its diagonal vector current vanishes identically, leaving scalar-mediated spin-independent (SI) interactions and gauge-mediated spin-dependent (SD) or velocity-suppressed interactions.

Integrating out the CP-even scalars yields the effective scalar interaction
\be
\mathcal{L}_{\mathrm{eff}}^{\mathrm{SI}}
=\frac12\sum_q C_q^S(\overline{N}_1N_1)(\bar{q}q),
\label{eq:effectiveSI}
\ee
where $C_q^S=\sum_{k=1}^{4}g_{h_kN_1N_1}^Sg_{h_kqq}/m_{h_k}^2$, with $g_{h_kN_1N_1}^S=O_{\chi k}\mathrm{Re}[(Y_N)_{11}]$ and $g_{h_kqq}=(Y_k^q)_{qq}$. The corresponding nucleon coupling is
\be
f_{\mathcal{N}}=m_{\mathcal{N}}\left[
\sum_{q=u,d,s}f_{Tq}^{(\mathcal{N})}\frac{C_q^S}{m_q}
+\frac{2}{27}f_{TG}^{(\mathcal{N})}
\sum_{q=c,b,t}\frac{C_q^S}{m_q}
\right],
\label{eq:scalarNucleon}
\ee
where $\mathcal{N}=p,n$, $f_{Tq}^{(\mathcal{N})}$ are the nucleon scalar form factors, and $f_{TG}^{(\mathcal{N})}=1-\sum_{q=u,d,s}f_{Tq}^{(\mathcal{N})}$ accounts for the heavy-quark contributions through the gluon operator~\cite{Ellis:2000ds}. The SI DM--nucleon cross section is
\be
\sigma_{\mathcal{N}}^{\mathrm{SI}}
=\frac{\mu_{\mathcal{N}}^2}{\pi}|f_{\mathcal{N}}|^2,
\label{eq:sigmaSI}
\ee
where $\mu_{\mathcal{N}}=M_{N_1}m_{\mathcal{N}}/(M_{N_1}+m_{\mathcal{N}})$ is the reduced mass. The contributions from different scalar mediators are summed coherently at the amplitude level.

The $Z'$ interaction in Eq.~(\ref{eq:DMgauge}) induces the effective operators
\be
\mathcal{L}_{\mathrm{eff}}^{Z'}=
\frac12\sum_q(\overline{N}_1\gamma^\mu\gamma_5N_1)
\left(C_q^{AV}\bar{q}\gamma_\mu q
+C_q^{AA}\bar{q}\gamma_\mu\gamma_5q\right),
\label{eq:effectiveSD}
\ee
where $C_q^{AV}=-g_N^Ag_q^V/m_{Z'}^2$ and $C_q^{AA}=-g_N^Ag_q^A/m_{Z'}^2$, with $g_N^A=-g_Rr\cos2\theta_N$ and $g_q^V=g_q^A=g_Rr(C_q)_{qq}/2$. The axial-vector--vector operator induces velocity- or momentum-suppressed scattering, whereas the axial-vector--axial-vector operator gives rise to the SD interaction,
\be
\sigma_{\mathcal{N}}^{\mathrm{SD}}
=\frac{3\mu_{\mathcal{N}}^2}{\pi}|a_{\mathcal{N}}|^2,
\label{eq:sigmaSD}
\ee
where $a_{\mathcal{N}}=\sum_{q=u,d,s}C_q^{AA}\Delta_q^{(\mathcal{N})}$ and $\Delta_q^{(\mathcal{N})}$ denotes the contribution of quark $q$ to the nucleon spin~\cite{Ellis:2000ds}.

Using $m_{Z'}\simeq2g_R|r|\La$, one obtains $C_q^{AA}\simeq(C_q)_{qq}\cos2\theta_N/(8\La^2)$, leading to the scaling $\sigma_{\mathcal{N}}^{\mathrm{SD}}\propto\cos^22\theta_N/\La^4$ at tree level. Remarkably, the explicit dependence on $g_R$ cancels in this limit. Near maximal Majorana mixing, the elastic gauge-mediated interaction is suppressed, while the sizable off-diagonal coupling may induce inelastic scattering, $N_1\mathcal{N}\to N_2\mathcal{N}$, provided that the mass splitting is sufficiently small.

When the tree-level interactions are suppressed, loop-induced contributions can become relevant. We estimate the leading corrections from scotogenic and gauge-mediated Higgs vertices, gauge penguins, and neutral gauge-boson box diagrams. These contributions modify the scalar, twist-2, and axial-vector effective interactions. The resulting nucleon amplitudes can be expressed schematically as
\be
f_{\mathcal{N}}^{\mathrm{tot}}
=f_{\mathcal{N}}+\delta f_{\mathcal{N}}^{h}
+f_{\mathcal{N}}^{\mathrm{box,S}}
+f_{\mathcal{N}}^{\mathrm{box,T}},
\hs
a_{\mathcal{N}}^{\mathrm{tot}}
=a_{\mathcal{N}}+a_{\mathcal{N}}^{\mathrm{peng}}
+a_{\mathcal{N}}^{\mathrm{box}},
\label{eq:loopDD}
\ee
where $\delta f_{\mathcal{N}}^{h}$ denotes the loop-induced Higgs contributions, while the remaining terms arise from gauge penguins and box diagrams. The SI and SD cross sections are then obtained from Eqs.~(\ref{eq:sigmaSI}) and (\ref{eq:sigmaSD}) using the corresponding corrected amplitudes.

\subsection{Numerical results}

To illustrate the DM phenomenology, we consider a benchmark near the pseudo-Dirac limit with $g_R=0.15$, $r=1$, $\La=33.297~\mathrm{TeV}$, $f_1=f_2=-1.039\times10^{-4}$, and $M_{12}=4.895~\mathrm{TeV}$. The resulting Majorana fermion masses are $M_{N_1}=4.8922~\mathrm{TeV}$ and $M_{N_2}=4.8971~\mathrm{TeV}$, corresponding to a small relative mass splitting $\Delta_2=10^{-3}$. The new gauge boson has a mass $m_{Z'}=9.989~\mathrm{TeV}$, close to the coannihilation resonance $M_{N_1}+M_{N_2}\simeq m_{Z'}$. The total decay width is $\Gamma_{Z'}=1.677~\mathrm{TeV}$, including the fermionic, scalar, and longitudinal gauge-boson channels. Given the relatively large width, $\Gamma_{Z'}/m_{Z'}\simeq0.168$, we retain the finite-width propagator in the thermal averaging.

For this benchmark, the Majorana mixing is maximal, such that $(C_N)_{11}=(C_N)_{22}=0$ and $|(C_N)_{12}|=1$. Consequently, the $s$-channel annihilation of identical Majorana pairs through $Z'$ vanishes, while the off-diagonal vector interaction drives efficient $N_1N_2$ coannihilation. At $x=25$, the equilibrium fractions of the two Majorana fermions are approximately $0.506$ and $0.494$, respectively, yielding $\langle\sigma_{\mathrm{eff}}v_{\mathrm{rel}}\rangle\simeq0.685~\mathrm{pb}$, of which approximately $89.6\%$ originates from fermionic final states and the remaining $10.4\%$ from scalar and longitudinal gauge-boson final states. The scotogenic Yukawa-mediated annihilation is estimated to be negligible owing to the large inert-scalar masses, which are around $33~\mathrm{TeV}$.

The conversion processes $N_1 f\leftrightarrow N_2 f$ maintain chemical equilibrium between the two Majorana species, with $\Gamma_{\mathrm{conv}}/H\simeq1.85\times10^7$ at freeze-out. This justifies the use of a single Boltzmann equation for their total abundance. Furthermore, the heavier state subsequently decays through $N_2\to N_1f\bar f$, with an estimated lifetime $\tau_{N_2}\simeq4.11\times10^{-8}~\mathrm{s}$, well before big-bang nucleosynthesis.

\begin{figure}[t]
\centering
\includegraphics[scale=0.4]{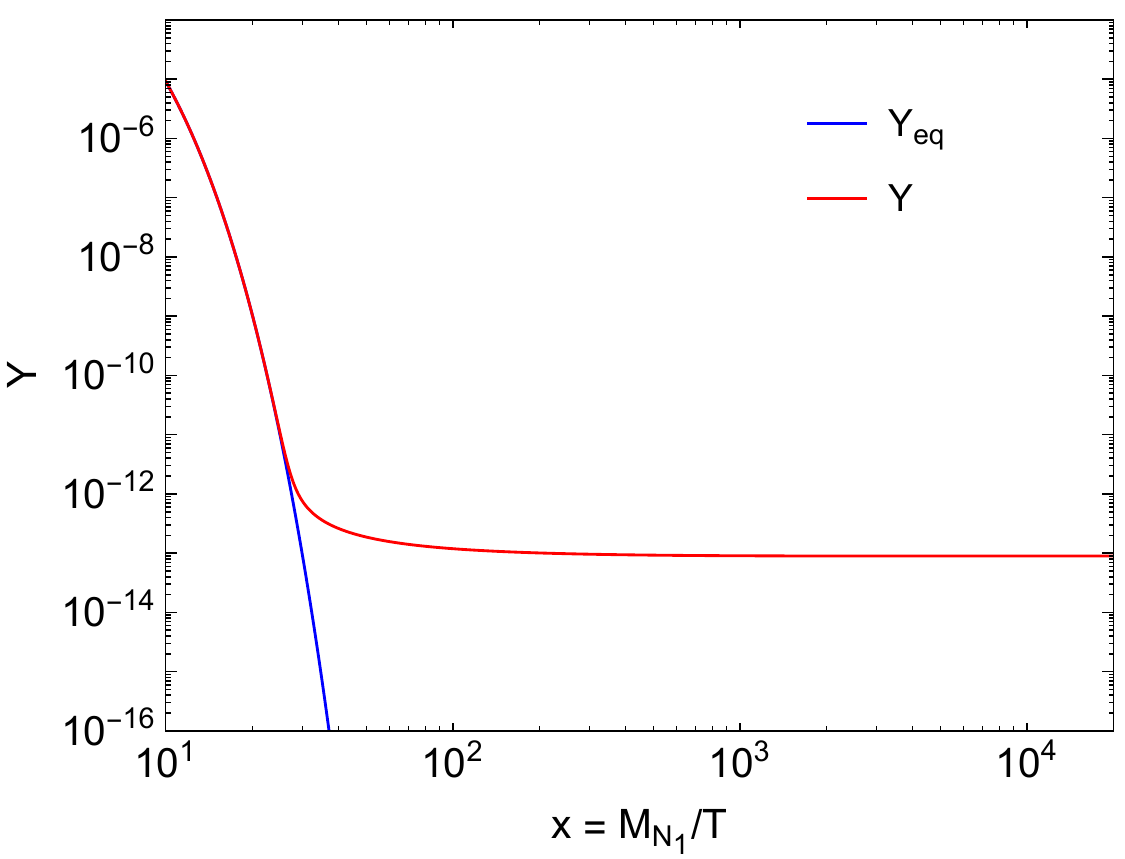}
\includegraphics[scale=0.395]{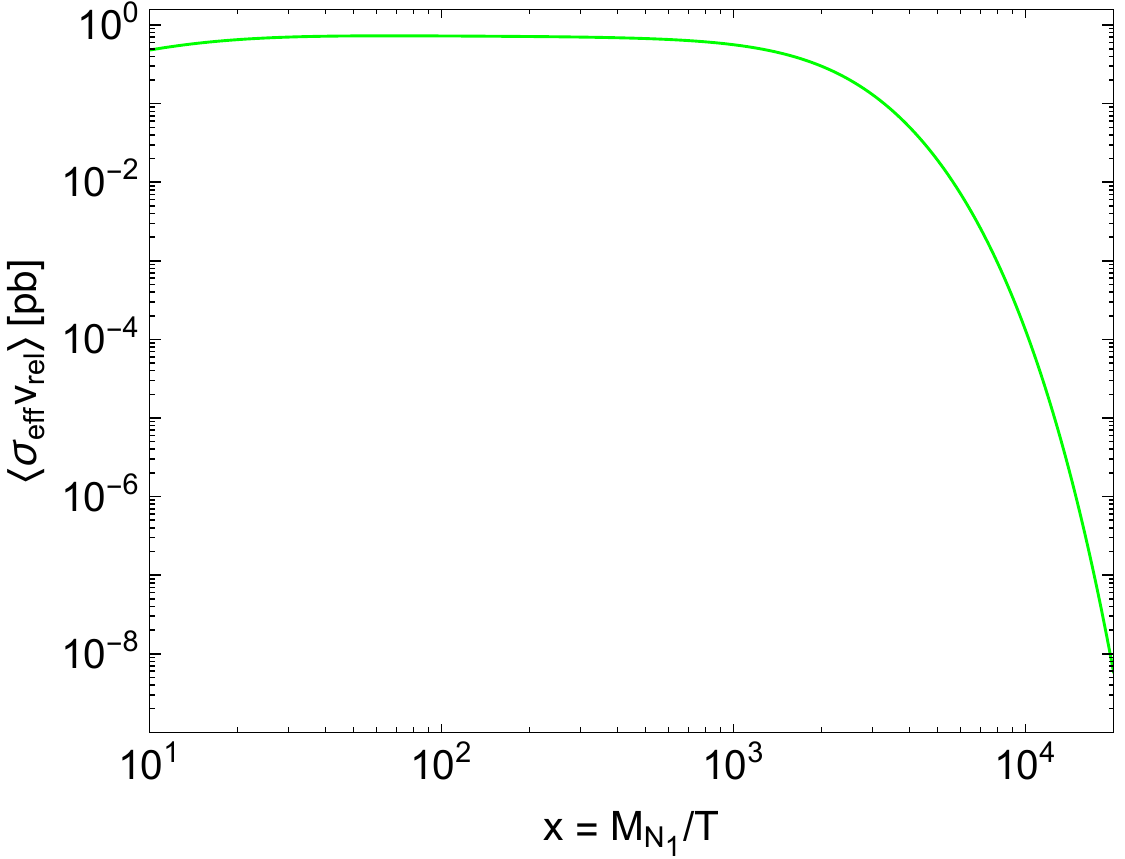}
\caption{Evolution of the total and equilibrium comoving abundances (left) and the effective thermally averaged annihilation cross section (right) as functions of $x=M_{N_1}/T$ for the representative DM benchmark.}
\label{fig:DMfreezeout}
\end{figure}

The numerical evolution of the total comoving abundance and the effective thermally averaged cross section is shown in Fig.~\ref{fig:DMfreezeout}. Defining freeze-out by $Y(x_f)=2Y_{\mathrm{eq}}(x_f)$, we obtain $x_f\simeq27.54$, corresponding to $T_{\mathrm{FO}}\simeq177.6~\mathrm{GeV}$. The asymptotic abundance is $Y_\infty=8.945\times10^{-14}$, yielding $\Omega_{N_1}h^2\simeq0.1200$,
in agreement with the observed DM relic abundance~\cite{Planck:2018vyg}.

Interestingly, the same Majorana mixing structure responsible for efficient coannihilation strongly suppresses direct detection. Since the diagonal $Z'N_1N_1$ coupling vanishes for the chosen benchmark, the elastic gauge-mediated scattering is absent at tree level. Although the off-diagonal coupling remains sizable, inelastic scattering $N_1N\to N_2N$ is kinematically forbidden in terrestrial DM experiments owing to the mass splitting $M_{N_2}-M_{N_1}\simeq4.89~\mathrm{GeV}$. Moreover, the small Majorana Yukawa couplings and suppressed scalar mixing lead to extremely weak scalar-mediated interactions.

The twist-2 contributions to the SI scattering amplitude are evaluated using the second moments of the CT18NNLO parton distribution functions at the common scale $\mu=m_{Z'}$~\cite{Hou:2019efy}. In this estimate, QCD evolution of the Wilson coefficients and independent matching onto gluon operators are neglected. The resulting SI and SD DM--nucleon cross sections are summarized in Table~\ref{tab:DMdirectdetection}. The total SI cross sections are smaller than their tree-level values due to destructive interference between the tree-level and loop-induced scalar amplitudes, leaving the twist-2 contributions dominant. Meanwhile, the SD interactions arise at the loop level for this benchmark and are dominated by gauge-boson box diagrams. The resulting SI and SD cross sections are of order $10^{-60}~\mathrm{cm}^2$ and $10^{-53}~\mathrm{cm}^2$, respectively, lying far below current direct-detection sensitivities~\cite{XENON:2018voc,LZ:2024zvo,PandaX:2024qfu,XENON:2019rxp}.

\begin{table}[t]
\centering
\begin{tabular}{lcc}
\hline\hline
Cross section & Proton & Neutron\\
\hline
$\sigma^{\mathrm{SI}}_{\mathrm{tree}}$& $1.21\times10^{-59}$ & $1.24\times10^{-59}$\\
$\sigma^{\mathrm{SI}}_{\mathrm{total}}$& $1.12\times10^{-60}$ & $8.29\times10^{-61}$\\
$\sigma^{\mathrm{SD}}_{\mathrm{tree}}$& $0$ & $0$\\
$\sigma^{\mathrm{SD}}_{\mathrm{total}}$& $6.23\times10^{-53}$ & $6.23\times10^{-53}$\\
\hline\hline
\end{tabular}
\caption{Representative SI and SD DM--nucleon scattering cross sections in units of $\mathrm{cm}^2$.}
\label{tab:DMdirectdetection}
\end{table}

Thus, the pseudo-Dirac structure provides a natural separation between the interactions governing thermal freeze-out and those relevant to direct detection. In particular, the off-diagonal gauge interaction allows efficient coannihilation in the early Universe without inducing appreciable elastic scattering in present-day DM experiments. Simultaneously, the small Majorana mass splitting suppresses the scotogenic contribution to light-neutrino masses, linking the DM phenomenology to the neutrino mass-generation mechanism.

\section{Cosmological phase transition and gravitational waves}\label{sec:GW}

The spontaneous breaking of $U(1)_R$ not only establishes the hierarchical vacuum structure and generates the Majorana masses but may also induce a first-order cosmological phase transition in the early Universe. Such a transition proceeds through the nucleation, expansion, and collision of bubbles of the broken phase, potentially producing a stochastic GW background. The resulting GW spectrum provides a complementary probe of the symmetry-breaking dynamics underlying fermion mass generation and DM phenomenology.

\subsection{Finite-temperature effective potential}\label{sec:thermalpotential}

Given the hierarchy $\La\gg v_3\gg v_2\gg v_1$, we focus on the high-scale phase transition associated with $U(1)_R$ symmetry breaking. Introducing a real background field $\varphi$ through $\chi=(\varphi+S_\chi+iA_\chi)/\sqrt{2}$ and setting the remaining scalar backgrounds to zero, the tree-level potential reduces to
\be
V_0(\varphi)=\frac12\mu_4^2\varphi^2+\frac14\la_4\varphi^4,
\label{eq:treepotentialGW}
\ee
where $\mu_4^2\simeq-\la_4\La^2$ follows from the stationarity condition in the hierarchical VEV limit. This one-dimensional treatment assumes that competing minima involving the electroweak doublets or inert scalars do not alter the thermal evolution. For the benchmarks considered below, we have numerically verified that the leading-order thermally corrected scalar mass matrices remain positive definite along all directions transverse to the $\chi$ field over the relevant field and temperature ranges, supporting this approximation.

Including quantum and thermal corrections, the effective potential is
\be
V_{\mathrm{eff}}(\varphi,T)=V_0(\varphi)+V_{\mathrm{CW}}(\varphi)
+V_{\mathrm{CT}}(\varphi)+V_T(\varphi,T)
+V_{\mathrm{daisy}}(\varphi,T),
\label{eq:thermalpotential}
\ee
where $V_{\mathrm{CW}}$, $V_{\mathrm{CT}}$, $V_T$, and $V_{\mathrm{daisy}}$ denote the Coleman--Weinberg correction, counterterm potential, thermal correction, and daisy contribution, respectively.

\paragraph{Zero-temperature effective potential.}

In the $\overline{\mathrm{MS}}$ scheme and Landau gauge, the Coleman--Weinberg correction is given by~\cite{Coleman:1973jx}
\be
V_{\mathrm{CW}}(\varphi)=
\sum_i\frac{(-1)^{F_i}n_i}{64\pi^2}m_i^4(\varphi)
\left[\ln\frac{m_i^2(\varphi)}{Q^2}-c_i\right],
\label{eq:CWpotential}
\ee
where $F_i=0$ ($1$) for bosons (fermions), $n_i$ counts the internal degrees of freedom, and $c_i=3/2$ for scalars and fermions and $5/6$ for gauge bosons. We choose the renormalization scale $Q=\La$.

The field-dependent scalar masses are obtained from the eigenvalues of the Hessian of the tree-level scalar potential,
\be
[\mathcal{M}_S^2(\varphi)]_{ab}
=\left.\frac{\partial^2V}{\partial s_a\partial s_b}
\right|_{\chi=\varphi/\sqrt{2}},
\label{eq:fielddependentScalar}
\ee
where $s_a$ denotes the 24 real scalar components and all other scalar backgrounds vanish. In particular, the radial and angular components of $\chi$ have squared masses $m_{S_\chi}^2(\varphi)=\mu_4^2+3\la_4\varphi^2$ and $m_{A_\chi}^2(\varphi)=\mu_4^2+\la_4\varphi^2$, while the $U(1)_R$ gauge boson has $m_{Z'}^2(\varphi)=4g_R^2r^2\varphi^2$.

The field-dependent Majorana mass matrix is
\be
\mathcal{M}_N(\varphi)=
\begin{pmatrix}
-f_1\varphi/\sqrt{2}&M_{12}\\
M_{12}&-f_2\varphi/\sqrt{2}
\end{pmatrix},
\label{eq:fielddependentMajorana}
\ee
with squared masses given by the eigenvalues of $\mathcal{M}_N^\dagger\mathcal{M}_N$. Unlike the $U(1)_R$ gauge boson, the two Majorana fermions remain massive in the symmetric phase for $M_{12}\neq0$.

To preserve the tree-level vacuum position and radial curvature at one-loop order, we introduce the counterterm potential
\be
V_{\mathrm{CT}}(\varphi)=
\frac12\delta\mu_4^2\varphi^2
+\frac14\delta\la_4\varphi^4.
\ee
Imposing $(V_{\mathrm{CW}}+V_{\mathrm{CT}})'|_{\varphi=\La}
=(V_{\mathrm{CW}}+V_{\mathrm{CT}})''|_{\varphi=\La}=0$, we obtain
\be
\delta\mu_4^2=\frac12V_{\mathrm{CW}}''(\La)
-\frac{3}{2\La}V_{\mathrm{CW}}'(\La),\hs
\delta\la_4=\frac{V_{\mathrm{CW}}'(\La)}{2\La^3}
-\frac{V_{\mathrm{CW}}''(\La)}{2\La^2},
\label{eq:countertermsGW}
\ee
where primes denote derivatives with respect to $\varphi$, and the Goldstone contributions to the derivatives are evaluated using an infrared prescription.

\paragraph{Finite-temperature corrections.}

The one-loop thermal correction is~\cite{Dolan:1973qd}
\be
V_T(\varphi,T)=\frac{T^4}{2\pi^2}
\left[
\sum_b n_bJ_B\left(\frac{m_b^2(\varphi)}{T^2}\right)
-\sum_f n_fJ_F\left(\frac{m_f^2(\varphi)}{T^2}\right)
\right],
\label{eq:thermalcorrection}
\ee
where
\be
J_B(y)=\int_0^\infty dx\,x^2\ln\left(1-e^{-\sqrt{x^2+y}}\right),\hs
J_F(y)=\int_0^\infty dx\,x^2\ln\left(1+e^{-\sqrt{x^2+y}}\right).
\ee
These thermal functions are evaluated numerically rather than relying solely on their high-temperature expansions. In particular, the interactions of $\chi$ with the $U(1)_R$ gauge boson and the inert scalars modify the effective potential through quantum and thermal corrections, potentially generating a barrier between the symmetric and broken phases.

\paragraph{Daisy resummation.}

To account for infrared-sensitive bosonic zero modes, we introduce the thermally corrected scalar mass matrix
\be
\overline{\mathcal{M}}_S^2(\varphi,T)
=\mathcal{M}_S^2(\varphi)+\Pi_S(T),
\label{eq:thermalmassmatrix}
\ee
where $\Pi_S(T)=T^2(C_S+C_G+C_F)$ at leading order in the high-temperature expansion, with $C_S$, $C_G$, and $C_F$ representing the scalar, gauge, and fermion contributions, respectively. The scalar contribution is obtained from the quartic potential $V_4$ as
\be
(C_S)_{ab}=\frac{1}{24}\sum_c
\frac{\partial^4V_4}{\partial s_a\partial s_b\partial s_c^2}.
\label{eq:scalarthermalselfenergy}
\ee
Note that the quartic interactions proportional to $\la_{53,\ldots,56}$ contribute neither directly to the field-dependent scalar mass matrix along the $\chi$ direction nor to the leading-order scalar thermal self-energies. The longitudinal gauge-boson mass matrix receives Debye corrections, $\overline{\mathcal{M}}_{G,L}^2=\mathcal{M}_{G,L}^2+\Pi_{G,L}(T)$, whereas the transverse gauge modes do not receive perturbative Debye masses at this order.

In the Arnold--Espinosa (AE) prescription~\cite{Arnold:1992rz}, the daisy contribution is
\be
V_{\mathrm{daisy}}^{\mathrm{AE}}(\varphi,T)
=-\frac{T}{12\pi}\sum_{b,0}n_{b,0}
\left[
\left(\overline{m}_b^2(\varphi,T)\right)^{3/2}
-\left(m_b^2(\varphi)\right)^{3/2}
\right],
\label{eq:AEpotential}
\ee
where the sum includes scalar zero modes and longitudinal gauge-boson polarizations. For comparison, in the Parwani prescription~\cite{Parwani:1991gq}, the bosonic masses subject to thermal resummation are replaced by their thermally corrected counterparts in both the Coleman--Weinberg and thermal potentials, without introducing a separate daisy contribution. Comparing the two prescriptions provides an indication of the sensitivity of our results to the thermal resummation scheme.
In the numerical analysis, we use the real part of the effective potential, normalized to the symmetric configuration as $\Delta V_{\mathrm{eff}}(\varphi,T)=V_{\mathrm{eff}}(\varphi,T)-V_{\mathrm{eff}}(0,T)$.

\subsection{Phase transition dynamics}\label{sec:PTdynamics}

The critical temperature $T_c$ is determined by the degeneracy of the symmetric and broken minima, $V_{\mathrm{eff}}(0,T_c)=V_{\mathrm{eff}}(\varphi_c,T_c)$, where $\varphi_c=\varphi_b(T_c)$ and $\varphi_b(T)$ denotes the broken minimum. The ratio $\varphi_c/T_c$ characterizes the discontinuity of the order parameter, whereas the actual transition history is determined by bubble nucleation, percolation, and completion.

\paragraph{Bubble nucleation.}

Assuming thermal tunneling dominates, the bubble nucleation rate per unit physical volume is approximated by~\cite{Linde:1981zj}
\be
\Gamma(T)=T^4\left(\frac{S_3(T)}{2\pi T}\right)^{3/2}
\exp\left[-\frac{S_3(T)}{T}\right],
\label{eq:nucleationrate}
\ee
where the three-dimensional Euclidean action is
\be
S_3(T)=4\pi\int_0^\infty dr\,r^2
\left[\frac12\left(\frac{d\varphi}{dr}\right)^2
+\Delta V_{\mathrm{eff}}(\varphi,T)\right].
\label{eq:bounceaction}
\ee
The bounce configuration satisfies
\be
\frac{d^2\varphi}{dr^2}+\frac{2}{r}\frac{d\varphi}{dr}
=\frac{\partial V_{\mathrm{eff}}(\varphi,T)}{\partial\varphi},
\label{eq:bounceequation}
\ee
with boundary conditions $d\varphi/dr|_{r=0}=0$ and $\varphi(r\to\infty)=0$. We solve this equation numerically using the overshoot--undershoot method.

To account for possible vacuum domination during supercooling, we adopt
\be
H^2(T)=\frac{8\pi}{3M_{\mathrm{Pl}}^2}
\left[\rho_{\mathrm{rad}}(T)+\rho_{\mathrm{vac}}\right],
\label{eq:HubblePT}
\ee
where $M_{\mathrm{Pl}}$ is the Planck mass, $\rho_{\mathrm{rad}}(T)=\pi^2g_*T^4/30$, and the false-vacuum energy density is approximated by $\rho_{\mathrm{vac}}=V_{\mathrm{eff}}(0,0)-V_{\mathrm{eff}}(\varphi_b(0),0)$. Assuming adiabatic cooling before reheating and approximately constant relativistic degrees of freedom, one has $dT/dt=-H(T)T$. The nucleation temperature $T_n$ is determined by the condition $\mathcal{N}(T_n)=\int_{T_n}^{T_c}(dT/T)\,\Gamma(T)/H^4(T)=1$, corresponding approximately to the nucleation of one critical bubble per Hubble volume.

\paragraph{Percolation and completion.}

The false-vacuum fraction is given by $P(T)=\exp[-I(T)]$, where~\cite{Turner:1992tz,Ellis:2018mja}
\be
I(T)=\frac{4\pi}{3}\int_T^{T_c}dT'
\frac{\Gamma(T')}{T'^4H(T')}
\left[\int_T^{T'}d\widetilde{T}
\frac{v_w(\widetilde{T})}{H(\widetilde{T})}\right]^3,
\label{eq:percolationintegral}
\ee
with $v_w$ denoting the bubble-wall velocity relative to the plasma. The percolation temperature $T_p$ is defined by $I(T_p)=0.34$, corresponding to approximately $29\%$ of space being converted into the broken phase.

Successful completion additionally requires that the physical false-vacuum volume decreases, $d[a^3(t)P(t)]/dt<0$, which yields
\be
3+T\frac{dI(T)}{dT}<0.
\label{eq:completioncondition}
\ee
We examine this condition at percolation and during the subsequent evolution. For definiteness, the completion temperature $T_f$ is determined by $P(T_f)=0.01$, together with the above condition. Only successfully completed transitions are retained for the GW analysis.

\paragraph{Characteristic duration and bubble separation.}

Under the adiabatic cooling approximation, the conventional inverse duration parameter is
\be
\frac{\beta}{H_*}
=T_*\left.\frac{d(S_3/T)}{dT}\right|_{T=T_*},
\label{eq:betaH}
\ee
where $T_*$ is a characteristic transition temperature. When $S_3/T$ develops a minimum during the transition, $\beta/H_*$ may become small or even negative, invalidating its interpretation as the inverse transition duration.

We therefore determine the characteristic length scale directly from the physical bubble number density,
\be
n_b(T)=T^3\int_T^{T_c}dT'
\frac{\Gamma(T')P(T')}{T'^4H(T')},
\label{eq:bubblenumberdensity}
\ee
and define the mean bubble separation at percolation as $R_*=n_b(T_p)^{-1/3}$. Motivated by the relation $R_*\simeq(8\pi)^{1/3}v_w/\beta$ for an exponentially increasing nucleation rate, we introduce
\be
\left(\frac{\beta}{H_*}\right)_{\mathrm{eff}}
\equiv\frac{(8\pi)^{1/3}v_w}{H_*R_*},
\label{eq:betaeffective}
\ee
where $H_*=H(T_p)$. This effective parameter allows the GW spectrum to be estimated even when the exponential nucleation approximation breaks down.

\subsection{Gravitational-wave spectra}
\label{sec:GWspectra}

A first-order cosmological phase transition can generate GWs through bubble collisions, sound waves, and magnetohydrodynamic turbulence. Assuming nonrunaway bubble walls, we focus on the latter two contributions. In the following, we take the percolation temperature as the reference source temperature, $T_*=T_p$, with $H_*=H(T_p)$.

\paragraph{Transition strength and energy budget.}

Defining the free-energy difference as $\Delta V(T)=V_{\mathrm{eff}}(0,T)-V_{\mathrm{eff}}(\varphi_b(T),T)$, the transition strength based on the trace anomaly and the released energy density are characterized, respectively, by
\bea
\alpha_\theta(T)&=&\frac{1}{\rho_{\mathrm{rad}}(T)}
\left[\Delta V(T)-\frac{T}{4}\frac{d\Delta V(T)}{dT}\right],
\label{eq:alphaTheta}\\
\alpha_\rho(T)&=&\frac{1}{\rho_{\mathrm{rad}}(T)}
\left[\Delta V(T)-T\frac{d\Delta V(T)}{dT}\right].
\label{eq:alphaRho}
\eea
We adopt $\alpha=\alpha_\theta(T_p)$ for the hydrodynamic efficiency factors and use $\alpha_\rho(T_p)$ to estimate reheating.

The efficiency factor $\kappa_{\mathrm{sw}}(\alpha,v_w)$ is determined using the hydrodynamic parametrizations appropriate to the bubble expansion regime~\cite{Espinosa:2010hh}. The fraction of the total energy density transferred to bulk fluid motion is $K=\kappa_{\mathrm{sw}}\alpha/(1+\alpha)$. The fractions associated with sound waves and turbulence are then $K_{\mathrm{sw}}=(1-\epsilon_{\mathrm{turb}})K$ and $K_{\mathrm{turb}}=\epsilon_{\mathrm{turb}}K$, respectively.

The acoustic lifetime is estimated as $\tau_{\mathrm{sw}}\simeq R_*/\overline{U}_f$, where $\overline{U}_f^2\simeq3K/4$ is the squared root-mean-square fluid velocity. The finite lifetime of the acoustic source is accounted for by the suppression factor~\cite{Guo:2020grp}
\be
\Upsilon_{\mathrm{sw}}=
1-\frac{1}{\sqrt{1+2H_*\tau_{\mathrm{sw}}}},
\label{eq:SWsuppression}
\ee
derived assuming radiation domination during the acoustic period.

\paragraph{Sound-wave contribution.}

The present-day GW spectrum generated by sound waves is parametrized as~\cite{Caprini:2015zlo,Caprini:2019egz}
\be
h^2\Omega_{\mathrm{sw}}(f)=
2.65\times10^{-6}
\left(\frac{H_*}{\beta_{\mathrm{eff}}}\right)
v_wK_{\mathrm{sw}}^2
\left(\frac{100}{g_*}\right)^{1/3}
\Upsilon_{\mathrm{sw}}S_{\mathrm{sw}}(f),
\label{eq:OmegaSW}
\ee
where $S_{\mathrm{sw}}(f)=(f/f_{\mathrm{sw}})^3
[7/(4+3(f/f_{\mathrm{sw}})^2)]^{7/2}$, and the characteristic frequency is
\be
f_{\mathrm{sw}}=1.9\times10^{-5}~\mathrm{Hz}
\frac{\beta_{\mathrm{eff}}}{H_*v_w}
\left(\frac{T_*}{100~\mathrm{GeV}}\right)
\left(\frac{g_*}{100}\right)^{1/6}.
\label{eq:fSW}
\ee

\paragraph{Turbulence contribution.}

The GW contribution from magnetohydrodynamic turbulence is~\cite{Caprini:2015zlo,Caprini:2019egz}
\be
h^2\Omega_{\mathrm{turb}}(f)=
3.35\times10^{-4}
\left(\frac{H_*}{\beta_{\mathrm{eff}}}\right)
v_wK_{\mathrm{turb}}^{3/2}
\left(\frac{100}{g_*}\right)^{1/3}
S_{\mathrm{turb}}(f),
\label{eq:OmegaTurb}
\ee
where $S_{\mathrm{turb}}(f)=(f/f_{\mathrm{turb}})^3/
[(1+f/f_{\mathrm{turb}})^{11/3}(1+8\pi f/h_*)]$,
\be
f_{\mathrm{turb}}=2.7\times10^{-5}~\mathrm{Hz}
\frac{\beta_{\mathrm{eff}}}{H_*v_w}
\left(\frac{T_*}{100~\mathrm{GeV}}\right)
\left(\frac{g_*}{100}\right)^{1/6},
\label{eq:fTurb}
\ee
and $h_*=1.65\times10^{-5}~\mathrm{Hz}
(T_*/100~\mathrm{GeV})(g_*/100)^{1/6}$ is the redshifted Hubble frequency in the reference radiation-dominated cosmology. The total GW spectrum is then given by $h^2\Omega_{\mathrm{GW}}(f)=h^2\Omega_{\mathrm{sw}}(f)+h^2\Omega_{\mathrm{turb}}(f)$.

\paragraph{Reheating and cosmological redshift.}

The standard spectral expressions assume radiation domination. For transitions accompanied by appreciable supercooling, the release of vacuum energy reheats the plasma and modifies the cosmological redshift. Assuming approximately instantaneous reheating, we estimate the reheating temperature from $\rho_{\mathrm{rad}}(T_{\mathrm{rh}})=[1+\alpha_\rho(T_p)]\rho_{\mathrm{rad}}(T_p)$. For approximately constant relativistic degrees of freedom, this gives
\be
T_{\mathrm{rh}}\simeq T_p[1+\alpha_\rho(T_p)]^{1/4}.
\label{eq:reheatingtemperature}
\ee
Assuming entropy conservation after reheating, the redshift factor is $a_{\mathrm{rh}}/a_0=(T_0/T_{\mathrm{rh}})[g_{*s,0}/g_{*s}(T_{\mathrm{rh}})]^{1/3}$. Taking $a_*\simeq a_{\mathrm{rh}}$ and keeping the dimensionless source parameters fixed, the frequency and amplitude correction factors relative to the standard radiation-dominated spectrum evaluated at $T_*=T_p$ are
\be
\mathcal{R}_f=\mathcal{R}_H\frac{T_{\mathrm{rh}}}{T_p},
\hs
\mathcal{R}_\Omega=\mathcal{R}_H^2,
\ee
where $\mathcal{R}_H=H(T_p)/H_{\mathrm{rad}}(T_{\mathrm{rh}})$ and $H_{\mathrm{rad}}^2(T)=8\pi\rho_{\mathrm{rad}}(T)/(3M_{\mathrm{Pl}}^2)$. The reheating-corrected spectrum is then estimated as
\be
h^2\Omega_{\mathrm{GW}}^{\mathrm{rh}}(f)
\simeq\mathcal{R}_\Omega
h^2\Omega_{\mathrm{GW}}^{(p)}
\left(\frac{f}{\mathcal{R}_f}\right),
\label{eq:GWreheating}
\ee
where $\Omega_{\mathrm{GW}}^{(p)}$ denotes the reference spectrum evaluated at the percolation temperature. This approximation accounts for the modified cosmological redshift but neglects the detailed evolution of the GW sources during reheating.

For the numerical analysis, we adopt $v_w=0.9$, $\epsilon_{\mathrm{turb}}=0.05$, and approximately constant relativistic degrees of freedom $g_*=g_{*s}=106.75$. The latter choice neglects possible corrections from additional particle species.

\paragraph{Detectability of the GW signal.}

We compare the predicted GW spectra with the power-law integrated sensitivities of LISA, B-DECIGO, DECIGO, BBO, and the Einstein Telescope. To quantify their detectability, we compute the signal-to-noise ratio (SNR),
\be
\mathrm{SNR}=
\left[
\mathcal{C}_{\mathrm{det}}t_{\mathrm{obs}}
\int_{f_{\min}}^{f_{\max}}df
\left(\frac{\Omega_{\mathrm{GW}}^{\mathrm{rh}}(f)}
{\Omega_{\mathrm{noise}}(f)}\right)^2
\right]^{1/2},
\label{eq:GWSNR}
\ee
where $t_{\mathrm{obs}}$ is the observation time, $\Omega_{\mathrm{noise}}(f)$ is the effective energy-density noise spectrum, and $\mathcal{C}_{\mathrm{det}}$ accounts for the detector configuration and noise convention. The detectability of each benchmark is assessed using the corresponding detector-specific SNR threshold.

\subsection{Numerical results}

We investigate the GW signatures of the representative DM benchmark discussed in the previous section, with $\La=33.2971$ TeV and $g_R=0.15$. To examine the sensitivity of the phase transition to the singlet self-interaction, we consider $\la_4=0.0565,\,0.057,\,0.05725$, keeping the other independent parameters unchanged and consistently redetermining $\mu_4^2$ and the corresponding counterterms. The thermal evolution is investigated using both the Arnold--Espinosa (AE) and Parwani resummation prescriptions.

\begin{table*}[t]
\centering
\begin{tabular}{ccccccccccc}
\hline\hline
$\la_4$ & Scheme
& $T_c$ & $T_n$ & $T_p$ & $T_f$
& $\alpha_\theta$ & $\alpha_\rho$
& $H_*R_*$ & $(\beta/H_*)_{\mathrm{eff}}$ & $T_{\mathrm{rh}}$\\
\hline
0.0565  & AE      & 13.042 & 5.792 & 4.797 & 4.220 & 0.418 & 0.424 & 0.1860 & 14.17 & 5.240\\
        & Parwani & 10.676 & 4.863 & 3.825 & 3.002 & 1.031 & 1.072 & 0.3444 & 7.66  & 4.588\\
\hline
0.057   & AE      & 13.112 & 6.441 & 5.716 & 5.460 & 0.214 & 0.230 & 0.0688 & 38.30 & 6.020\\
        & Parwani & 10.737 & 5.521 & 4.895 & 4.663 & 0.395 & 0.451 & 0.0723 & 36.45 & 5.373\\
\hline
0.05725 & AE      & 13.146 & 6.682 & 6.015 & 5.802 & 0.177 & 0.195 & 0.0545 & 48.36 & 6.289\\
        & Parwani & 10.767 & 5.739 & 5.180 & 4.999 & 0.318 & 0.377 & 0.0536 & 49.18 & 5.611\\
\hline\hline
\end{tabular}
\caption{Characteristic phase transition parameters for different values of $\la_4$ obtained using the Arnold--Espinosa and Parwani prescriptions. All temperatures are given in units of TeV.}
\label{tab:GWparameters}
\end{table*}

The resulting phase transition parameters are summarized in Table~\ref{tab:GWparameters}. All six cases exhibit a strong first-order phase transition with appreciable supercooling and satisfy both the percolation and completion conditions. In particular, the transition is completed well before DM freeze-out, which occurs at $T\simeq178$ GeV for the representative benchmark. Hence, the associated entropy release precedes the establishment of the final DM relic abundance.

\begin{figure*}[t]
\centering
\includegraphics[width=0.47\textwidth]{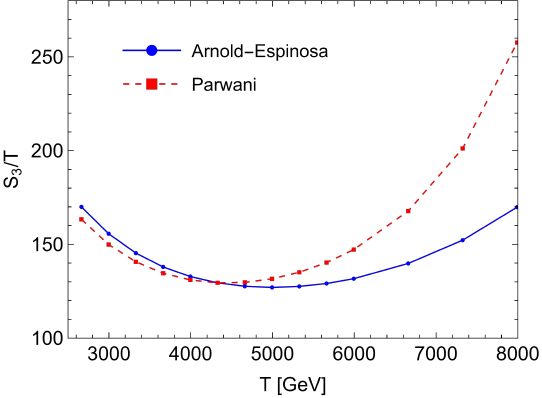}
\includegraphics[width=0.45\textwidth]{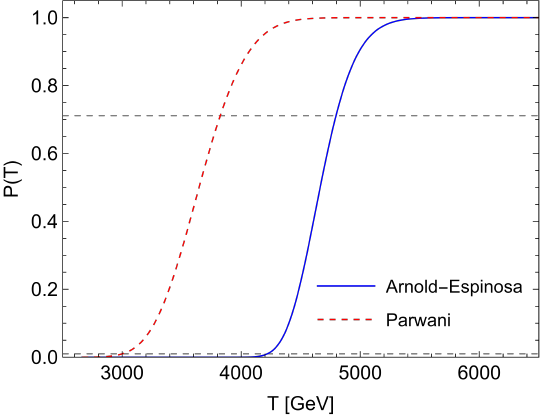}
\caption{Temperature dependence of the thermal bounce action $S_3/T$ (left) and false-vacuum probability $P(T)$ (right) for $\la_4=0.0565$. The blue solid and red dashed curves correspond to the Arnold--Espinosa and Parwani prescriptions, respectively. The horizontal gray dashed lines in the right panel indicate the percolation and completion thresholds, $P(T_p)=e^{-0.34}$ and $P(T_f)=0.01$, respectively.}
\label{fig:GWtransition}
\end{figure*}

As illustrated in Fig.~\ref{fig:GWtransition}, the thermal bounce action for $\la_4=0.0565$ exhibits a nonmonotonic temperature dependence, resulting in negative values of the conventional inverse-duration parameter $\beta/H_*$ at percolation. The exponential nucleation approximation is therefore inappropriate, and the characteristic GW source scale is instead determined from the mean bubble separation $R_*$. The resulting effective inverse-duration parameters are $(\beta/H_*)_{\mathrm{eff}}\simeq14.17$ and $7.66$ for the AE and Parwani prescriptions, respectively.

\begin{figure}[t]
\centering
\includegraphics[scale=1]{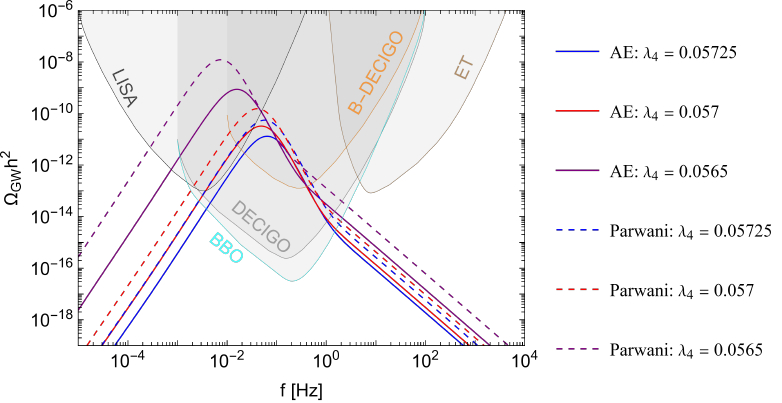}
\caption{Predicted stochastic GW spectra for different values of $\la_4$. The solid and dashed curves correspond to the Arnold--Espinosa and Parwani prescriptions, respectively. The shaded regions represent the detection reach estimated from the power-law integrated sensitivities of LISA, B-DECIGO, DECIGO, BBO, and ET~\cite{Caprini:2015zlo,Yagi:2011wg,Kawamura:2020pcg,AEDGE:2019nxb,Schmitz:2020syl}.}
\label{fig:GWspectrum}
\end{figure}

As shown in Fig.~\ref{fig:GWspectrum}, the GW spectra are dominated by sound waves, with a subleading contribution from magnetohydrodynamic turbulence. Increasing $\la_4$ reduces the supercooling, transition strength, and mean bubble separation, thereby suppressing the GW amplitude and shifting the peak toward higher frequencies. For all three values of $\la_4$, the Parwani prescription predicts stronger GW signals than the AE prescription.

\begin{table*}[t]
\centering
\begin{tabular}{ccccccccc}
\hline\hline
& & & & \multicolumn{5}{c}{SNR}\\
\cline{5-9}
$\la_4$ & Scheme & $f_{\mathrm{peak}}$ [Hz]
& $h^2\Omega_{\mathrm{GW}}^{\mathrm{peak}}$
& LISA & B-DECIGO & DECIGO & BBO & ET\\
\hline
0.0565 & AE
& $1.58\times10^{-2}$ & $8.71\times10^{-10}$
& $1.09\times10^4$ & $1.35\times10^3$ & $3.66\times10^5$ & $9.18\times10^5$ & 0.072\\
& Parwani
& $7.38\times10^{-3}$ & $1.22\times10^{-8}$
& $5.84\times10^5$ & $4.96\times10^3$ & $2.55\times10^6$ & $3.40\times10^6$ & 0.301\\
\hline
0.057 & AE
& $4.87\times10^{-2}$ & $3.27\times10^{-11}$
& 27.2 & 274 & $3.20\times10^5$ & $1.33\times10^6$ & 0.014\\
& Parwani
& $4.08\times10^{-2}$ & $1.53\times10^{-10}$
& 203 & 990 & $9.68\times10^5$ & $3.78\times10^6$ & 0.045\\
\hline
0.05725 & AE
& $6.42\times10^{-2}$ & $1.32\times10^{-11}$
& 5.23 & 165 & $2.27\times10^5$ & $1.05\times10^6$ & 0.009\\
& Parwani
& $5.74\times10^{-2}$ & $5.54\times10^{-11}$
& 29.7 & 589 & $7.71\times10^5$ & $3.41\times10^6$ & 0.027\\
\hline\hline
\end{tabular}
\caption{Peak frequencies, peak amplitudes, and estimated signal-to-noise ratios of the predicted GW spectra. The observation times are four years for the space-based detectors and five years for ET. The adopted SNR detection thresholds are $10$, $8$, $10$, $10$, and $5$ for LISA, B-DECIGO, DECIGO, BBO, and ET, respectively~\cite{Caprini:2015zlo,Yagi:2011wg,Kawamura:2020pcg,AEDGE:2019nxb,Schmitz:2020syl}.}
\label{tab:GWdetectability}
\end{table*}

As summarized in Table~\ref{tab:GWdetectability}, the peak frequencies and amplitudes span the ranges $7.38\times10^{-3}\lesssim f_{\mathrm{peak}}\lesssim6.42\times10^{-2}$ Hz and $1.32\times10^{-11}\lesssim h^2\Omega_{\mathrm{GW}}^{\mathrm{peak}}\lesssim1.22\times10^{-8}$, respectively. Under the adopted detector noise models and observation times, all six cases are potentially detectable by B-DECIGO, DECIGO, and BBO, five by LISA, and none by ET.

Despite the quantitative sensitivity to $\la_4$ and the thermal resummation prescription, both prescriptions predict potentially observable GW signals at the symmetry-breaking scale accommodating the observed DM relic abundance. Gravitational waves thus provide a complementary cosmological probe of the model.

\section{\label{conclusion}Conclusion}
We have investigated a family-dependent $U(1)_R$ extension of the SM that connects fermion mass hierarchies, neutrino masses, DM, and GWs within a common gauge framework. Radiatively induced VEVs of two Higgs doublets account for the observed charged-fermion mass hierarchies without strongly hierarchical Yukawa couplings, while the interplay between the type-I seesaw and scotogenic mechanisms generates two nonzero light-neutrino masses. A residual discrete symmetry emerging from $U(1)_R$ symmetry breaking stabilizes the Majorana DM candidate.

Near the pseudo-Dirac limit, the Majorana mixing structure enables efficient gauge-mediated coannihilation while strongly suppressing direct detection. For a representative symmetry-breaking scale of $\La\simeq33.3$ TeV, a DM candidate with mass around $4.9$ TeV reproduces the observed relic abundance, with estimated spin-independent and spin-dependent DM--nucleon cross sections of order $10^{-60}$ and $10^{-53}$ $\mathrm{cm}^2$, respectively.

At the same symmetry-breaking scale, the breaking of $U(1)_R$ can proceed through a strong first-order cosmological phase transition that completes well before DM freeze-out. Although the predicted GW spectra depend sensitively on the scalar self-coupling and thermal resummation prescription, both the Arnold--Espinosa and Parwani prescriptions yield potentially observable signals at future space-based GW observatories. Thus, despite the strongly suppressed direct detection signals, GWs provide a complementary avenue for probing the underlying gauge symmetry connecting fermion mass generation and DM.

\section*{Acknowledgments}

This research is funded by the Vietnam National Foundation for Science and Technology Development (NAFOSTED) under grant number NAFOSTED-TT-NCB-DL-2026-066.

\bibliographystyle{JHEP}

\bibliography{combine}

\end{document}